\pdfoutput=1
\documentclass[a4paper]{article}
\usepackage[margin=2.5cm]{geometry}
\usepackage{comment}
\usepackage{setspace}
\usepackage[utf8]{inputenc}
\usepackage[T1]{fontenc}

\usepackage{amsmath, amsthm}
\usepackage{mathtools}
\usepackage{amssymb, mathrsfs}

\usepackage{titlesec}
\titleformat*{\section}{\large\bfseries}
\titleformat*{\subsection}{\normalsize\bfseries}
\titleformat{\paragraph}[runin]
  {\normalfont\slshape}
  {\theparagraph}
  {1em}
  {}
  [. ]

\DeclareMathOperator{\Var}{var}

\usepackage{graphicx}
\usepackage{caption}
\usepackage{subcaption}
\usepackage{booktabs}
\usepackage{threeparttable}
\usepackage{calc}
\usepackage{siunitx}
\usepackage{multirow}
\usepackage{tabularx}
\usepackage{etoolbox}
\robustify\bfseries

\usepackage[round,authoryear]{natbib}
\usepackage[colorlinks=true,allcolors=blue]{hyperref}

\usepackage{authblk}

\theoremstyle{plain}
\newtheorem{proposition}{Proposition}
\newtheorem{corollary}{Corollary}
\theoremstyle{definition}

\newcommand{\appendixsetup}{%
  \normalsize
  \renewcommand{\thesection}{\Alph{section}}%
  \renewcommand{\thesubsection}{\thesection.\arabic{subsection}}%
  \titleformat{\section}
    {\normalfont\Large\bfseries}
    {Appendix \thesection}{1em}{}%
  \titleformat{\subsection}
    {\normalfont\large\bfseries}
    {\thesubsection}{1em}{}%
  \numberwithin{equation}{section}%
  \numberwithin{table}{section}%
  \numberwithin{figure}{section}%
}

\apptocmd{\appendix}{\appendixsetup}{}{}

\title{\large{\textbf{
Endogenous Global Value Chain Reconfiguration:\\ The Role of Trade Fragmentation
}}}

\author[1]{\text{Jiyoung Kim}\thanks{Email: jiyoung@okayama-u.ac.jp}}
\author[2]{\text{Satoshi Nakano}\thanks{Email: nakano@n-fukushi.ac.jp}}
\author[3]{\text{Kazuhiko Nishimura}\thanks{Email: nishimura@lets.chukyo-u.ac.jp}}

\affil[1]{Faculty of Humanities and Social Sciences, Okayama University, Japan}
\affil[2]{Faculty of Economics, Nihon Fukushi University, Japan}
\affil[3]{Institute of Economics, Chukyo University, Japan}

\date{\small \today}

\begin{document}
\maketitle

\begin{abstract}
We quantify how trade fragmentation and domestic reshoring reshape both deterministic productivity and second-order stochastic macroeconomic impedance (Mean Sinking) in global value chains (GVCs). Developing a three-tier nested Armington--CES production network across $44$ economies and $56$ industries solved globally via an $l_\infty$-contraction mapping, we estimate all three elasticity tiers internally from WIOD (2000--2014) at a unified three-year horizon using leave-one-out foreign price instruments (Tier~1) and simultaneous orthogonal 2SLS (Tiers~2 and~3). Goods trade strongly rejects single-tier Armington ($\hat{\eta} = 0.879$ vs.\ $\hat{\epsilon} = 0.158$, $p = 0.001$). Counterfactual simulations establish four findings. First, GVCs provide a universal volatility and $1\%$ left-tail shield across all $44$ economies. Second, exact tier decomposition reveals that $73\%$ of Armington impedance originates at the domestic--import seam (Tier~2), bifurcating economies into Pooling-Dominant ($17/44$) and Seam-Dominant ($27/44$) regimes in expectation. Third, under regional bloc tariffs, two-thirds of incremental stochastic impedance stems from endogenous intermediate cost-share swelling inside Tier~1. Fourth, punitive regional tariffs above $108\%$ induce \emph{tariff overshooting}, deteriorating Mean Sinking beyond complete localization while amplifying deterministic losses by up to $38\%$ relative to Cobb--Douglas.
\end{abstract}

\section{Introduction}
\label{sec:intro}

Supply-chain disruptions, geopolitical rivalries, and the resurgence of industrial policy have placed the architecture of global value chains (GVCs) at the center of macroeconomic debate. Policymakers increasingly invoke national resilience to justify decoupling from geopolitical rivals, erecting regional trade blocs, or reshoring intermediate production. Yet assessing the macroeconomic cost of trade fragmentation requires answering two intertwined questions: how much does fragmentation lower the \emph{deterministic} level of aggregate productivity, and how does it alter the \emph{stochastic} propagation of microeconomic shocks---specifically, aggregate volatility, left-tail crash risk, and the systematic downward shift in expected aggregate productivity (\emph{Mean Sinking}, or macroeconomic impedance) induced by nonlinear input complementarity?

Standard quantitative trade models struggle to answer both questions jointly for two reasons. First, log-linear and Cobb--Douglas multi-country input--output models freeze nominal expenditure shares across all price and tariff regimes. By exact linearity, their stochastic Mean Sinking is identically zero, their deterministic tariff losses grow only linearly in log tariff wedges, and their shock propagation distribution is invariant to tariffs. Second, existing nonlinear GVC studies that incorporate constant elasticity of substitution (CES) aggregators typically import long-run trade elasticities from disparate external gravity regressions while calibrating domestic production elasticities separately. Mixing incompatible adjustment horizons across tiers obscures how short-to-medium-run complementarities interact when trade barriers rise abruptly.

This paper bridges both gaps by integrating a globally exact three-tier nested Armington--CES production network with an internally consistent, three-tier structural instrumental variables (IV) estimation framework using the World Input--Output Database (WIOD, 2000--2014, $44$ economies $\times$ $56$ industries; \citealp{timmer2015illustrated, timmer2016anatomy}). In our model, every active sector combines domestic primary factors and $56$ composite intermediate inputs at Tier~1 (producer CES elasticity $\sigma_{jk}$), splits each intermediate and final good between domestic and imported bundles at Tier~2 (Upper-Armington elasticity $\epsilon_i$), and aggregates bilateral foreign varieties subject to ad valorem trade barriers $\theta_{ik\ell}$ at Tier~3 (Lower-Armington elasticity $\eta_i$). Crucially, we prove that the resulting nonlinear fixed-point system in log producer prices forms an $l_\infty$-contraction mapping on any invariant viability domain for \emph{arbitrary finite real elasticities} $(\sigma_{jk}, \epsilon_i, \eta_i) \in \mathbb{R}$---including non-positive estimates---and admits an unconditionally unique global solution. This theoretical guarantee enables exact global equilibrium computation without log-linear approximations or ad hoc parameter truncation.

Empirically, we recognize that the statistical degrees of freedom available for price-based identification vary across tiers, and estimate each tier at the finest granularity supported by credible instruments at a unified three-year difference horizon ($h = 3$). At Tier~1, where producers choose across $57$ inputs, 2010 gross-output-weighted leave-one-out foreign price instruments identify country-by-industry elasticities $\hat{\sigma}_{jk}$ across $1{,}697$ validated cells ($71.3\%$ of global gross output), revealing strong gross complementarity (pooled $\hat{\sigma} = 0.498$, $F_{\mathrm{cl}} = 538.6$; median $\hat{\sigma}_{jk} = 0.500$, with $81.1\%$ strictly below unity), monotone Le Chatelier adjustment across $h \in \{1, 2, 3, 5\}$, and pronounced national complementarity characters ranging from precision-manufacturing hubs (Japan $0.15$, United States $0.16$, Germany $0.33$) to entrep\^{o}t economies (Netherlands $0.97$). At Tiers~2 and~3, orthogonal bilateral and effective exchange-rate instruments simultaneously identify $(\hat{\eta}_i, \hat{\epsilon}_i)$ via three-way fixed-effects 2SLS with two-way clustered standard errors. For goods trade, we formally reject single-tier Armington equality ($\hat{\eta} = 0.879$ vs.\ $\hat{\epsilon} = 0.158$, $p = 0.001$), with $50$ of $56$ individual industries passing joint \citet{sanderson2016weak} conditional first-stage $F \ge 10$. Methodologically, we also demonstrate why index-free nested logit \citep{berry1994estimating} estimators collapse to weak instruments ($\text{SW-}F_2 = 1.0$) whenever short-to-medium-run $\eta_i$ lies near unity, establishing orthogonal price-decomposition 2SLS using chained Sato--Vartia \citep{sato1976ideal, vartia1976ideal} import price indices as the uniquely well-identified simultaneous estimator in this regime.

Combining our estimated three-tier network with cell-specific dual TFP innovation volatilities $\hat{\tau}_{jk}$ (whose near-zero cross-border and cross-industry correlations validate independent shock draws) and $2{,}000$ antithetic Monte Carlo realizations yields four principal macroeconomic findings:

\begin{enumerate}
  \item \textbf{Universal Volatility and Left-Tail Shielding.} Comparing the calibrated 2010 global value chain (\texttt{Baseline\_GVC}) against a \emph{primarity-preserving} domestic localization benchmark (\texttt{Pure\_LVC}) that holds every sector's primary factor share $\alpha_{jk}$ fixed, we find that international production sharing reduces aggregate TFP volatility and mitigates $1\%$ left-tail crashes in \emph{all $44$ of $44$ economies}. Complete localization raises world GDP-weighted volatility by $43.7\%$ (from $0.943\%$ to $1.355\%$) and deepens the global $1\%$ left-tail crash by $1.08$ percentage points (from $-2.315\%$ to $-3.393\%$).

  \item \textbf{Tier~2 Seam Dominance and Mean Sinking Bifurcation.} Because Mean Sinking vanishes identically under Cobb--Douglas, single-tier counterfactuals deliver an exact additive decomposition of global impedance ($-0.0764\%$): domestic production complementarity at Tier~1 accounts for $63.5\%$ ($-0.0485\%$), while $73.1\%$ of all international Armington impedance arises at the domestic--import seam (Tier~2: $-0.0201\%$) rather than bilateral exporter switching (Tier~3: $-0.0074\%$). Comparing GVC against \texttt{Pure\_LVC} exposes a structural tug-of-war between Tier~1 international risk-pooling benefits ($+0.0453\%\text{p}$ globally) and newly created Armington seam drag ($-0.0275\%\text{p}$). Although world expected productivity improves under GVC ($+0.0174\%\text{p}$), countries bifurcate into $17$ \emph{Pooling-Dominant} economies ($32.2\%$ of world GDP, including Japan, China, the United Kingdom, Mexico, and Taiwan), where GVC improves both tails and means, and $27$ \emph{Seam-Dominant} economies ($67.8\%$ of world GDP, comprising low-volatility major economies such as the United States, Germany, and France as well as import-intensive open hubs), where GVC substantially shields the left tail while Armington seam drag marginally outweighs Tier~1 pooling in expectation.

  \item \textbf{Endogenous Cost-Share Swelling under Trade Fragmentation.} Simulating bilateral \texttt{Decoupling} (West vs.\ China/Russia) and three-bloc \texttt{Regional Blocs} across tariffs $\theta \in [0\%, 200\%]$ uncovers a \emph{double jeopardy}. Under \texttt{Regional Blocs}, structural complementarity amplifies deterministic TFP losses relative to Cobb--Douglas by $+20.9\%$ at $\theta = 100\%$ ($-14.15\%$ vs.\ $-11.70\%$) and $+37.8\%$ at $\theta = 200\%$ ($-25.56\%$ vs.\ $-18.55\%$). Simultaneously, tariffs degrade stochastic resilience: at $\theta = 50\%$, world Mean Sinking worsens by $-0.0084$ percentage points. Exact tier decomposition reveals that two-thirds ($-0.0056\%\text{p}$) of this tariff-induced impedance originates \emph{inside Tier~1}---not at the border---because higher landed import prices cause import-intensive intermediate cost shares $\tilde{\gamma}_{ijk}(\theta)$ to swell endogenously while compressing domestic primarity $\tilde{\alpha}_{jk}(\theta)$.

  \item \textbf{Tariff Overshooting beyond Autarky.} Under short-to-medium-run complementarity, punitive tariffs do not smoothly guide a global value chain toward domestic localization. Because high tariffs expand rather than extinguish expenditure shares on indispensable foreign inputs, a heavily tariffed fragmented economy retains full Tier~2/3 seam drag while compounding Tier~1 endogenous share swelling. Under \texttt{Regional Blocs}, world Mean Sinking crosses below the \texttt{Pure\_LVC} benchmark ($-0.0938\%$) above $\theta \approx 108\%$ and deteriorates to $-0.1081\%$ at $\theta = 200\%$---$15.2\%$ worse in stochastic impedance than complete domestic localization.
\end{enumerate}

Finally, to address the econometric trade-off between cross-country IV pooling and country-specific domestic-good heterogeneity, we perform a comprehensive sensitivity analysis replacing Tier~2 $\hat{\epsilon}_i$ with country-by-product Sato--Vartia first-difference NLS estimates ($\hat{\epsilon}_{ik}^{\mathrm{SV}}$ across $1{,}949$ interior cells). All four core findings prove remarkably robust: $44/44$ economies retain strict left-tail shielding, cross-country net Mean Sinking rankings correlate at $\rho = +0.9440$ ($40/44$ regime agreement), and regional $50\%$ tariff costs remain virtually invariant (deterministic loss $-7.440\%$ vs.\ $-7.617\%$; incremental Mean Sinking $-0.0081\%\text{p}$ vs.\ $-0.0084\%\text{p}$), while revealing sharper national domestic-good characters (near-Leontief domestic complementarity in Japan and Germany versus greater domestic substitutability in the United States, which shifts into the Pooling-Dominant regime).

\paragraph{Related Literature}
Our paper contributes to three active strands of research. First, it extends the literature on nonlinear shock propagation in production networks \citep{acemoglu2012network, baqaee2019macroeconomic, carvalho2021supply} to a three-tier multi-country trade architecture, providing an exact global contraction-mapping solver and an exact tier decomposition of second-order Mean Sinking. Second, it contributes to the empirical estimation of production and nested Armington elasticities \citep{armington1969theory, atalay2017important, feenstra2018search, boehm2019input} by jointly estimating all three tiers from WIOD at a unified three-year horizon, formally testing $H_0\!: \eta = \epsilon$ with \citet{sanderson2016weak} diagnostics, and documenting the weak-IV failure of Berry-type specifications when $\eta \approx 1$. Third, it advances the quantitative assessment of GVC resilience and geoeconomic fragmentation \citep{caselli2020diversification, bonadio2021global, eppinger2021decoupling, grossman2023supply} by demonstrating that endogenous Tier~1 cost-share swelling turns punitive tariffs into an impedance trap strictly inferior to both open GVCs and full localization.

The remainder of the paper is organized as follows. Section~\ref{sec:theory} develops the three-tier nested CES model, establishes the global $l_\infty$-contraction theorem, and derives the exact tier decompositions and primarity-preserving LVC benchmark. Section~\ref{sec:estimation} describes the WIOD dataset and presents our three-tier structural IV estimates and TFP volatility audit. Section~\ref{sec:baseline_gvc_lvc} compares \texttt{Baseline\_GVC} against \texttt{Pure\_LVC}, establishing universal tail shielding, Tier~2 seam dominance, and the Pooling-Dominant/Seam-Dominant bifurcation. Section~\ref{sec:fragmentation} examines bilateral decoupling and regional bloc fragmentation across $\theta \in [0\%, 200\%]$, uncovering Tier~1 endogenous share swelling and tariff overshooting. Section~\ref{sec:sensitivity} evaluates sensitivity to country-by-product Tier~2 heterogeneity (\texttt{SV\_Loc}). Section~\ref{sec:conclusion} concludes with policy implications and directions for future research. Mathematical proofs and analytical derivations are collected in Appendix~\ref{app:proofs}.
\section{Theoretical Framework}
\label{sec:theory}

We develop a static multi-country, multi-sector general equilibrium production network with three-tier nested constant elasticity of substitution (CES) technologies. The model generalizes the nonlinear input--output propagation framework to an international setting with bilateral trade barriers, allowing us to characterize both deterministic level losses and second-order stochastic impedance without relying on log-linear approximations.

\subsection{Three-Tier Nested Armington--CES Production Network}
\label{sec:model_setup}

Consider a global economy comprising $R$ countries and regions indexed by $k, \ell \in \{1, \dots, R\}$ and $N$ sectors indexed by $i, j \in \{1, \dots, N\}$. Each active country--sector pair $(j, k)$ produces a distinct variety under constant returns to scale and perfect competition using domestic primary factors and $N$ composite intermediate inputs. Let $p_{jk} > 0$ denote the producer price of sector $j$ in country $k$, normalized by the domestic primary factor price $p_{0k} = 1$, and let $z_{jk} > 0$ denote a Hicks-neutral sectoral total factor productivity (TFP) shock.

Production costs are governed by a three-tier nested CES unit cost structure calibrated around a baseline equilibrium with zero incremental tariffs and unit shocks ($\ln z_{jk} = 0$, $p_{jk} = 1$):

\begin{enumerate}
  \item \textsl{Tier 1 (Producer CES, elasticity $\sigma_{jk} \in \mathbb{R}$):} Sector $j$ in country $k$ combines domestic primary factors (baseline share $\alpha_{jk} \in (0, 1]$, hereafter \emph{primarity}) and composite intermediate goods $i = 1, \dots, N$ (baseline shares $\gamma_{ijk} \ge 0$, with $\alpha_{jk} + \sum_{i=1}^{N} \gamma_{ijk} = 1$):
  \begin{equation}
    p_{jk} = z_{jk}^{-1} \left[ \alpha_{jk} + \sum_{i=1}^{N} \gamma_{ijk}\, c_{ijk}^{\,1-\sigma_{jk}} \right]^{\frac{1}{1-\sigma_{jk}}},
    \label{eq:tier1}
  \end{equation}
  where $c_{ijk}$ is the composite price of intermediate good $i$ faced by sector $j$ in country $k$.

  \item \textsl{Tier 2 (Upper-Armington CES, elasticity $\epsilon_i \in \mathbb{R}$):} Each composite intermediate input $i$ aggregates the domestically produced variety ($p_{ik}$, baseline share $\omega_{ijk} \in [0, 1]$) and an imported composite ($b_{ik}$, baseline share $1 - \omega_{ijk}$):
  \begin{equation}
    c_{ijk} = \left[ \omega_{ijk}\, p_{ik}^{\,1-\epsilon_i} + (1 - \omega_{ijk})\, b_{ik}^{\,1-\epsilon_i} \right]^{\frac{1}{1-\epsilon_i}}.
    \label{eq:tier2}
  \end{equation}

  \item \textsl{Tier 3 (Lower-Armington CES, elasticity $\eta_i \in \mathbb{R}$):} The imported composite aggregates varieties sourced from foreign countries $\ell \neq k$ (baseline bilateral import shares $\mu_{ik\ell} \ge 0$, $\sum_{\ell \neq k} \mu_{ik\ell} = 1$) subject to ad valorem bilateral trade barriers $\theta_{ik\ell} \ge 0$ (with $\theta_{ikk} = 0$):
  \begin{equation}
    b_{ik} = \left[ \sum_{\ell \neq k} \mu_{ik\ell} \bigl((1 + \theta_{ik\ell})\, p_{i\ell}\bigr)^{1-\eta_i} \right]^{\frac{1}{1-\eta_i}}.
    \label{eq:tier3}
  \end{equation}
\end{enumerate}

Whenever any elasticity equals unity, the corresponding CES aggregator converges continuously to its Cobb--Douglas limit, e.g., $\lim_{\sigma_{jk} \to 1} \ln p_{jk} = -\ln z_{jk} + \sum_{i=1}^{N} \gamma_{ijk} \ln c_{ijk}$. For each country $k$, aggregate final demand is represented by a Cobb--Douglas price index over the $N$ composite final goods (expenditure shares $\lambda_{ik} \ge 0$, $\sum_{i=1}^{N} \lambda_{ik} = 1$):
\begin{equation}
  \ln P_k = \sum_{i=1}^{N} \lambda_{ik} \ln c_{ik}^{\mathrm{FD}},
  \label{eq:final_demand}
\end{equation}
where $c_{ik}^{\mathrm{FD}}$ and $b_{ik}^{\mathrm{FD}}$ follow the exact same Tier~2 and Tier~3 forms as \eqref{eq:tier2}--\eqref{eq:tier3}, using baseline final-demand domestic shares $\omega_{ik}^{\mathrm{FD}}$ and bilateral import shares $\mu_{ik\ell}^{\mathrm{FD}}$.

A defining feature of this nested system is \emph{endogenous expenditure-share reconfiguration}. By Shephard's lemma, the equilibrium cost shares at any price vector $\mathbf{p}$ respond endogenously to relative prices and tariffs:
\begin{align}
  \tilde{\alpha}_{jk}(\mathbf{p}) &= \alpha_{jk} \left( z_{jk} p_{jk} \right)^{\sigma_{jk} - 1},
  & \tilde{\gamma}_{ijk}(\mathbf{p}) &= \gamma_{ijk} \left( \frac{c_{ijk}}{z_{jk} p_{jk}} \right)^{1 - \sigma_{jk}}, \label{eq:endo_t1} \\
  \tilde{\omega}_{ijk}(\mathbf{p}) &= \omega_{ijk} \left( \frac{p_{ik}}{c_{ijk}} \right)^{1 - \epsilon_i},
  & \tilde{\mu}_{ik\ell}(\mathbf{p}) &= \mu_{ik\ell} \left( \frac{(1 + \theta_{ik\ell})\, p_{i\ell}}{b_{ik}} \right)^{1 - \eta_i}. \label{eq:endo_t23}
\end{align}
Under gross complementarity ($\sigma_{jk}, \epsilon_i, \eta_i < 1$), a tariff-induced rise in $(1 + \theta_{ik\ell}) p_{i\ell}$ raises rather than lowers the nominal expenditure shares on tariff-exposed foreign inputs ($\tilde{\mu}_{ik\ell}$, $1 - \tilde{\omega}_{ijk}$) and on import-intensive intermediate bundles inside Tier~1 ($\tilde{\gamma}_{ijk}$), simultaneously compressing domestic primarity $\tilde{\alpha}_{jk}$.

\subsection{Global Equilibrium Solution via \texorpdfstring{$l_\infty$}{l-infinity}-Contraction Mapping}
\label{sec:contraction}

Let $\mathbf{x} = (x_{jk}) \in \mathbb{R}^{RN}$ denote the vector of log producer prices, $x_{jk} \equiv \ln p_{jk}$. Substituting \eqref{eq:tier2} and \eqref{eq:tier3} into \eqref{eq:tier1} yields the nonlinear fixed-point system
\begin{equation}
  \mathbf{x} = T(\mathbf{x}; \ln \mathbf{z}, \boldsymbol{\theta}), \qquad
  [T(\mathbf{x}; \ln \mathbf{z}, \boldsymbol{\theta})]_{jk} \equiv -\ln z_{jk} + \ln g_{jk}(\mathbf{x}; \boldsymbol{\theta}),
  \label{eq:fixed_point}
\end{equation}
where $\ln g_{jk}(\mathbf{x}; \boldsymbol{\theta}) \equiv \frac{1}{1-\sigma_{jk}} \ln \bigl(\alpha_{jk} + \sum_{i=1}^{N} \gamma_{ijk} \exp((1-\sigma_{jk}) \ln c_{ijk}(\mathbf{x}; \boldsymbol{\theta}))\bigr)$. Because our empirical estimates feature strong complementarity---including cells with $\hat{\sigma}_{jk} \le 0$ or $\hat{\epsilon}_i \le 0$---solving \eqref{eq:fixed_point} globally requires a convergence guarantee that does not restrict elasticities to be positive or close to unity.

\begin{proposition}[Existence, Uniqueness, and $l_\infty$-Contraction]
\label{prop:contraction}
Assume $\alpha_{jk} \in (0, 1]$ for all active sectors $(j, k)$ and allow arbitrary finite real elasticities $(\sigma_{jk}, \epsilon_i, \eta_i) \in \mathbb{R}$. Suppose $(\ln \mathbf{z}, \boldsymbol{\theta})$ lies in the economic viability domain such that $T(\cdot; \ln \mathbf{z}, \boldsymbol{\theta})$ maps a compact box $\mathcal{B} = [\underline{x}, \overline{x}]^{RN} \subset \mathbb{R}^{RN}$ into itself. Then:
\begin{enumerate}
  \item $T$ is a strict contraction on $\mathcal{B}$ with respect to the $l_\infty$-norm, with contraction modulus
  \begin{equation}
    q \equiv 1 - \underline{\alpha} < 1, \qquad
    \underline{\alpha} \equiv \min_{j,k} \inf_{\mathbf{x} \in \mathcal{B}} \tilde{\alpha}_{jk}(\mathbf{x}) > 0.
    \label{eq:modulus}
  \end{equation}
  \item There exists a unique equilibrium log-price vector $\mathbf{x}^*(\ln \mathbf{z}; \boldsymbol{\theta}) \in \mathcal{B}$, and the Picard iteration $\mathbf{x}^{(m+1)} = T(\mathbf{x}^{(m)}; \ln \mathbf{z}, \boldsymbol{\theta})$ converges geometrically to $\mathbf{x}^*$ from any $\mathbf{x}^{(0)} \in \mathcal{B}$.
\end{enumerate}
\end{proposition}

\begin{proof}[Proof sketch]
Each nested log-CES aggregator is smooth, weakly increasing, and translation-invariant in its log-price arguments for every finite real elasticity. By the mean value theorem and Shephard's lemma \eqref{eq:endo_t1}--\eqref{eq:endo_t23}, the Jacobian $J_T(\mathbf{x})$ has nonnegative entries everywhere, and its row sums satisfy
\begin{equation*}
  \sum_{i=1}^{N} \sum_{\ell=1}^{R} \frac{\partial [T(\mathbf{x})]_{jk}}{\partial x_{i\ell}}
  = \sum_{i=1}^{N} \tilde{\gamma}_{ijk}(\mathbf{x}) \Bigl[ \tilde{\omega}_{ijk}(\mathbf{x}) + \bigl(1 - \tilde{\omega}_{ijk}(\mathbf{x})\bigr) \sum_{\ell \neq k} \tilde{\mu}_{ik\ell}(\mathbf{x}) \Bigr]
  = 1 - \tilde{\alpha}_{jk}(\mathbf{x}).
\end{equation*}
Since $\alpha_{jk} > 0$ and $\mathcal{B}$ is compact, $\underline{\alpha} = \min_{j,k} \inf_{\mathbf{x} \in \mathcal{B}} \tilde{\alpha}_{jk}(\mathbf{x}) > 0$. Hence $\|J_T(\mathbf{x})\|_\infty \le 1 - \underline{\alpha} < 1$ uniformly on $\mathcal{B}$, and Banach's fixed-point theorem yields uniqueness and geometric convergence. (Full details, including unconditional global uniqueness on $\mathbb{R}^{RN}$ and explicit viability bounds under $\sigma_{jk} < 1$, are provided in Appendix~\ref{app:proofs}.)
\end{proof}

Proposition~\ref{prop:contraction} also illuminates the link between trade barriers and network amplification: under $\sigma_{jk} < 1$, higher tariffs raise intermediate prices $c_{ijk}$ and compress endogenous primarity $\tilde{\alpha}_{jk}(\mathbf{x})$, pushing the local spectral radius $1 - \tilde{\alpha}_{jk}(\mathbf{x})$ closer to unity and intensifying feedback loops across the production network.

\subsection{Aggregate Productivity, Mean Sinking, and Tariff Amplification}
\label{sec:impedance}

Following the dual aggregation approach, we measure country $k$'s real aggregate productivity (or real income per unit of domestic primary factor) by the Dual Aggregation Factor,
\begin{equation}
  a_k(\ln \mathbf{z}; \boldsymbol{\theta}) \equiv -\ln P_k\bigl(\mathbf{x}^*(\ln \mathbf{z}; \boldsymbol{\theta}); \boldsymbol{\theta}\bigr).
  \label{eq:daf}
\end{equation}
Under independent log-normal sectoral TFP innovations, $\ln z_{jk} \sim \mathcal{N}(0, \tau_{jk}^2)$, we decompose $a_k$ orthogonally into its deterministic tariff-distorted level $\bar{a}_k(\boldsymbol{\theta})$ and its stochastic deviation $\tilde{a}_k$:
\begin{equation}
  \bar{a}_k(\boldsymbol{\theta}) \equiv a_k(\mathbf{0}; \boldsymbol{\theta}), \qquad
  \tilde{a}_k(\ln \mathbf{z}; \boldsymbol{\theta}) \equiv a_k(\ln \mathbf{z}; \boldsymbol{\theta}) - \bar{a}_k(\boldsymbol{\theta}).
  \label{eq:det_stoch_split}
\end{equation}
From the equilibrium distribution of $\tilde{a}_k$, we evaluate three distributional statistics: (i) \emph{Mean Sinking} (or macroeconomic impedance), $\mathrm{MS}_k \equiv \mathbb{E}[\tilde{a}_k]$; (ii) aggregate volatility, $\mathrm{SD}_k \equiv \sqrt{\Var(\tilde{a}_k)}$; and (iii) left-tail crash risk, $\mathrm{Q01}_k \equiv F_{\tilde{a}_k}^{-1}(0.01)$.

Two analytical properties clarify why complementarity generates both \emph{double jeopardy} and \emph{tariff overshooting}:

\paragraph{1. Second-Order Jensen Impedance}
Expanding any log-CES aggregator $\ln \mathcal{C}(\mathbf{y}) = \frac{1}{1-\varrho} \ln \bigl(\sum_m s_m e^{(1-\varrho) y_m}\bigr)$ to second order around $\bar{\mathbf{y}}$ yields
\begin{equation}
  \mathbb{E}\bigl[\ln \mathcal{C}(\mathbf{y})\bigr] \approx \sum_m s_m \mathbb{E}[y_m] + \frac{1 - \varrho}{2}\, \mathbb{E}\bigl[\Var_{s}(\mathbf{y})\bigr],
  \label{eq:jensen_ces}
\end{equation}
where $\Var_s(\mathbf{y}) \equiv \sum_m s_m (y_m - \sum_n s_n y_n)^2$ is the share-weighted dispersion across input prices. Because $a_k = -\ln P_k$, every complementary CES node ($\varrho < 1$) converts relative price dispersion into a systematic downward shift in expected aggregate productivity ($\mathrm{MS}_k < 0$). Under Cobb--Douglas technologies ($\sigma_{jk} = \epsilon_i = \eta_i = 1$), the entire nested log-price system becomes globally affine in $\ln \mathbf{z}$, so all higher-order curvature terms vanish identically and $\mathrm{MS}_k^{\mathrm{CD}} \equiv 0$ (Appendix~\ref{app:cd_exact}).

\paragraph{2. Endogenous Share Swelling and Tariff Overshooting}
For a uniform tariff rate $\theta$ imposed on a subset of bilateral links $\mathcal{L}$, applying the envelope theorem (Shephard's lemma) to the deterministic equilibrium $\bar{a}_k(\theta)$ yields
\begin{equation}
  \frac{\partial \bar{a}_k(\theta)}{\partial \ln(1 + \theta)} = -\tilde{s}_k^{\mathcal{L}}(\theta),
  \label{eq:det_envelope}
\end{equation}
where $\tilde{s}_k^{\mathcal{L}}(\theta)$ is country $k$'s total (direct plus indirect) equilibrium expenditure share falling on tariffed links $\mathcal{L}$. Under Cobb--Douglas technologies, $\tilde{s}_k^{\mathcal{L}}(\theta)$ is invariant to $\theta$, so deterministic losses grow linearly in $\ln(1+\theta)$ and stochastic impedance remains identically zero. Under gross complementarity ($\sigma_{jk}, \epsilon_i, \eta_i < 1$), by contrast, $\tilde{s}_k^{\mathcal{L}}(\theta)$ is strictly increasing in $\theta$: deterministic losses accelerate nonlinearly relative to the Cobb--Douglas benchmark, while simultaneously the endogenous swelling of intermediate shares $\tilde{\gamma}_{ijk}(\theta)$ inside Tier~1 and the persistence of complementary cross-border seams ($\tilde{\omega}_{ijk}(\theta) \in (0,1)$) amplify the second-order variance term in \eqref{eq:jensen_ces}. Consequently, high tariffs do not smoothly drive a complementary GVC toward autarky; instead, they trap the economy in an intermediate regime where Tier~1 share swelling compounds Tier~2/3 seam drag, allowing stochastic Mean Sinking to deteriorate beyond complete domestic localization (\emph{tariff overshooting}).

\subsection{Primarity-Preserving Pure LVC Benchmark and Exact Tier Decomposition}
\label{sec:decomp_theory}

Comparing the baseline global value chain (\texttt{Baseline\_GVC}, $\boldsymbol{\theta} = \mathbf{0}$) against domestic reshoring requires isolating the \emph{spatial geometry} of cross-border sourcing from the \emph{depth of roundabout production}. We therefore construct a \emph{Primarity-Preserving Pure Local Value Chain} (\texttt{Pure\_LVC}) benchmark in which every active sector retains the exact same primary factor share $\alpha_{jk}$ (and hence total intermediate share $1 - \alpha_{jk}$) as in \texttt{Baseline\_GVC}, while all intermediate and final-demand imports are reallocated proportionally to active domestic sectors:
\begin{equation}
  \omega_{ijk}^{\mathrm{LVC}} = \omega_{ik}^{\mathrm{FD,LVC}} = 1, \qquad
  \gamma_{ijk}^{\mathrm{LVC}} = (1 - \alpha_{jk}) \frac{\gamma_{ijk}\, \mathbb{I}_{ik}}{\sum_{m=1}^{N} \gamma_{mjk}\, \mathbb{I}_{mk}},
  \label{eq:pure_lvc}
\end{equation}
where $\mathbb{I}_{ik} = 1$ if sector $i$ is active in country $k$ and $0$ otherwise (with $\alpha_{jk}^{\mathrm{LVC}} = 1$ if no domestic intermediate is active, and $\lambda_{ik}^{\mathrm{LVC}} = \lambda_{ik}\mathbb{I}_{ik} / \sum_m \lambda_{mk}\mathbb{I}_{mk}$). By construction, \texttt{Pure\_LVC} eliminates all Armington seams (Tiers~2 and~3) while preserving each country's domestic production roundaboutness and Tier~1 elasticities $\sigma_{jk}$.

Because Mean Sinking vanishes identically under Cobb--Douglas ($\sigma_{jk} = \epsilon_i = \eta_i = 1$), evaluating counterfactuals in which only a single tier retains its empirical CES elasticities while the other two tiers are set to unity yields an exact four-way additive decomposition of Baseline GVC Mean Sinking:
\begin{equation}
  \mathrm{MS}_k^{\mathrm{GVC}}
  = \mathrm{MS}_k^{\mathrm{T1}} + \mathrm{MS}_k^{\mathrm{T2}} + \mathrm{MS}_k^{\mathrm{T3}} + \mathrm{Inter}_k,
  \label{eq:decomp_level}
\end{equation}
where $\mathrm{Inter}_k$ captures higher-order cross-tier curvature interactions. Furthermore, since Tiers~2 and~3 are inactive under \texttt{Pure\_LVC} ($\mathrm{MS}_k^{\mathrm{LVC}} \equiv \mathrm{MS}_k^{\mathrm{T1,LVC}}$), the net Mean Sinking gain from international production sharing, $\Delta \mathrm{MS}_k \equiv \mathrm{MS}_k^{\mathrm{GVC}} - \mathrm{MS}_k^{\mathrm{LVC}}$, decomposes exactly into four economically distinct forces:
\begin{equation}
  \Delta \mathrm{MS}_k
  = \underbrace{\bigl(\mathrm{MS}_k^{\mathrm{T1,GVC}} - \mathrm{MS}_k^{\mathrm{LVC}}\bigr)}_{\text{Tier 1 Risk-Pooling Benefit } (\mathrm{Pool}_k^{\mathrm{T1}})}
  + \underbrace{\mathrm{MS}_k^{\mathrm{T2,GVC}}}_{\text{Tier 2 Seam Drag } (\mathrm{Drag}_k^{\mathrm{T2}})}
  + \underbrace{\mathrm{MS}_k^{\mathrm{T3,GVC}}}_{\text{Tier 3 Sourcing Drag } (\mathrm{Drag}_k^{\mathrm{T3}})}
  + \mathrm{Inter}_k.
  \label{eq:decomp_net}
\end{equation}
Equation~\eqref{eq:decomp_net} reveals a structural tug-of-war: GVC integration lowers input price variance entering Tier~1 through international risk pooling ($\mathrm{Pool}_k^{\mathrm{T1}} > 0$), while simultaneously introducing new complementary cross-border seams at Tiers~2 and~3 ($\mathrm{Drag}_k^{\mathrm{T2}}, \mathrm{Drag}_k^{\mathrm{T3}} < 0$). We classify countries with $\Delta \mathrm{MS}_k \ge 0$ as \emph{Pooling-Dominant} and those with $\Delta \mathrm{MS}_k < 0$ as \emph{Seam-Dominant}. Analogously, for any tariff regime $\boldsymbol{\theta} > \mathbf{0}$, the incremental tariff-induced Mean Sinking $\Delta \mathrm{MS}_k(\boldsymbol{\theta}) \equiv \mathrm{MS}_k(\boldsymbol{\theta}) - \mathrm{MS}_k^{\mathrm{GVC}}$ admits the exact tier decomposition
\begin{equation}
  \Delta \mathrm{MS}_k(\boldsymbol{\theta})
  = \Delta \mathrm{MS}_k^{\mathrm{T1}}(\boldsymbol{\theta})
  + \Delta \mathrm{MS}_k^{\mathrm{T2}}(\boldsymbol{\theta})
  + \Delta \mathrm{MS}_k^{\mathrm{T3}}(\boldsymbol{\theta})
  + \Delta \mathrm{Inter}_k(\boldsymbol{\theta}),
  \label{eq:decomp_tariff}
\end{equation}
enabling us to quantify precisely how much of the stochastic cost of trade fragmentation originates from endogenous cost-share swelling within Tier~1 versus direct Armington distortion at Tiers~2 and~3.

\section{Data and Three-Tier Structural IV Estimation}
\label{sec:estimation}

A central methodological objective of this paper is to calibrate every elasticity and shock parameter of the three-tier nested CES network internally from a single harmonized dataset, without importing long-run trade elasticities from external studies. Doing so ensures that all three tiers share a common adjustment horizon and data-generating process.

\subsection{Data and Identification Resolution Across Tiers}
\label{sec:data_resolution}

We use the 2016 release of the World Input--Output Database \citep[WIOD;][]{timmer2015illustrated, timmer2016anatomy}, covering $T = 15$ annual observations from 2000 to 2014 across $R = 44$ economies ($43$ individual countries plus the Rest of the World, ROW) and $N = 56$ ISIC Rev.~4 industries ($23$ goods sectors in sections A--C and $33$ service sectors). Nominal bilateral intermediate flows $Z_{t}$, final demand flows $FD_{t}$ (excluding inventory changes to ensure nonnegativity), sectoral value added $V_{jk,t}$, and gross output $Y_{jk,t}$ are taken from the World Input--Output Tables (WIOT) in current U.S.\ dollars. Domestic producer price indices $p_{jk,t}$ (gross-output deflators) and value-added deflators come from the WIOD Socio-Economic Accounts (SEA) in local currency units (LCU), linked to the WIOT via annual nominal exchange rates $e_{k,t}$ (U.S.\ dollars per unit of LCU). All baseline network shares ($\alpha_{jk}, \gamma_{ijk}, \omega_{ijk}, \mu_{ik\ell}, \lambda_{ik}$) are calibrated to the base year 2010 ($p_{jk,2010} = 1$). Domestic primary factor prices $p_{0k,t}$ are constructed as each country's nominal-to-real aggregate value-added deflator, yielding relative producer prices $p_{jk,t} / p_{0k,t}$ in LCU and common-currency producer prices $r_{i\ell,t} \equiv e_{\ell,t}\, p_{i\ell,t}$ in U.S.\ dollars.

An inherent structural feature of multi-country input--output panels is that the statistical degrees of freedom available for price-based identification differ sharply across the three tiers:
\begin{itemize}
  \item \textsl{Tier~1 ($\sigma_{jk}$):} Each producer $(j, k)$ chooses across up to $N + 1 = 57$ inputs (primary factors plus $56$ intermediate bundles) over time, providing $200$--$500$ input--year observations per cell and permitting \emph{country-by-industry} IV identification of $\hat{\sigma}_{jk}$.
  \item \textsl{Tier~3 ($\eta_i$) and Tier~2 ($\epsilon_i$):} For each good $i$, bilateral imports vary across $43$ importers, $42$ foreign exporters, and $T$ years. While bilateral switching ($\eta_i$) varies along the exporter dimension $\ell$, the domestic-versus-import margin ($\epsilon_i$) is a binary choice whose relative price $b_{ik,t} / r_{ik0,t}$ varies only across $(k, t)$---and not across purchasing industries $j$ or partner countries $\ell$. Consequently, pooling across the $43$ countries enables \emph{industry-specific} simultaneous IV identification of $(\hat{\eta}_i, \hat{\epsilon}_i)$, whereas country-by-product $\epsilon_{ik}$ has at most $14$ annual time-series differences per cell and cannot be credibly instrumented cell by cell.
\end{itemize}
Our empirical design therefore estimates each tier at the finest granularity supported by credible instrumental variables---country-by-industry $\hat{\sigma}_{jk}$ at Tier~1 and industry-specific simultaneous 2SLS $(\hat{\eta}_i, \hat{\epsilon}_i)$ at Tiers~2 and~3---and explicitly relaxes the cross-country homogeneity of $\epsilon_i$ in Section~\ref{sec:sensitivity} using country-by-product Sato--Vartia FD-NLS ($\hat{\epsilon}_{ik}$).

To map bilateral prices into composite price indices for estimation, we aggregate foreign export prices into a chained multi-input Sato--Vartia \citep{sato1976ideal, vartia1976ideal} import price index $b_{ik,t}$ using conditional bilateral import shares $\tilde{s}_{ik\ell,t} \equiv M_{ik\ell,t} / M_{ik,t}$, and combine domestic and imported prices into the composite intermediate price $c_{ik,t}$ using domestic intermediate shares $s_{ik0,t}^{\mathrm{int}} \equiv D_{ik,t} / (D_{ik,t} + M_{ik,t})$.\footnote{As verified in Table~\ref{tab:tier23_simultaneous}, replacing the multi-input Sato--Vartia import price index with a chained T\"{o}rnqvist index leaves all group-level Armington estimates identical to the third decimal place.} Throughout, we adopt overlapping $h$-year log differences $\Delta_h y_t \equiv y_t - y_{t-h}$ with $h = 3$ as our baseline horizon, filtering out short-run inventory noise and annual deflator measurement error while preserving first-stage power over the $15$-year sample.

\subsection{Tier 1 Estimation: Producer CES Elasticities and National Characters}
\label{sec:est_tier1}

From the Shephard cost-share condition \eqref{eq:endo_t1}, log cost shares $s_{ijk,t}$ ($i = 0, 1, \dots, N$, with $c_{0k,t} \equiv p_{0k,t}$) satisfy
\begin{equation}
  \Delta_h \ln s_{ijk,t}
  = (1 - \sigma_{jk})\, \Delta_h \ln \!\left(\frac{c_{ik,t}}{p_{0k,t}}\right)
  + \delta_{jkt} + u_{ijk,t},
  \label{eq:est_t1}
\end{equation}
where the sector--time fixed effect $\delta_{jkt} \equiv -(1 - \sigma_{jk}) \Delta_h \ln(z_{jk,t} p_{jk,t} / p_{0k,t})$ absorbs sectoral TFP shocks, output prices, and factor-price levels. Equation~\eqref{eq:est_t1} is estimated by weighted 2SLS with midpoint share weights $\frac{1}{2}(s_{ijk,t} + s_{ijk,t-h})$ on active input pairs ($s_{ijk,t}, s_{ijk,t-h} > 0.005$), absorbing $\delta_{jkt}$ via weighted within-transformation.

Because domestic demand shocks to input $i$ simultaneously raise its expenditure share $s_{ijk,t}$ and its domestic price $c_{ik,t}$, OLS estimates of $(1 - \sigma_{jk})$ suffer from upward simultaneity bias (downward bias on $\sigma_{jk}$). We instrument $\Delta_h \ln(c_{ik,t} / p_{0k,t})$ with the 2010 gross-output-weighted leave-one-out foreign price change of the same industry $i$,
\begin{equation}
  Z_{ik,t}^{\mathrm{LOO}}
  \equiv \sum_{\ell \neq k} \frac{Y_{i\ell,2010}}{\sum_{m \neq k} Y_{im,2010}}\,
  \Delta_h \ln \!\left(\frac{p_{i\ell,t}}{p_{0\ell,t}}\right),
  \label{eq:iv_t1}
\end{equation}
with $Z_{0k,t}^{\mathrm{LOO}} \equiv 0$ for primary factors. Global industry-specific supply shifts (e.g., commodity, semiconductor, or energy cost shocks) induce strong comovement in relative prices across countries while remaining orthogonal to idiosyncratic domestic input-demand shocks in sector $(j, k)$. Standard errors and first-stage $F$-statistics ($F_{\mathrm{cl}}$) are clustered by input $i$ in country-by-industry regressions and by country $k$ in pooled regressions.

Table~\ref{tab:tier1_estimates} summarizes the Tier~1 estimates across horizons $h \in \{1, 2, 3, 5\}$. Three patterns stand out:
\begin{enumerate}
  \item \textbf{Strong gross complementarity and Le Chatelier monotonicity:} In Panel~A, the global pooled elasticity rises monotonically with the adjustment horizon, from $\hat{\sigma} = 0.376$ ($h = 1$) to $0.442$ ($h = 2$), $0.498$ ($h = 3$, $\mathrm{SE} = 0.046$, $F_{\mathrm{cl}} = 538.6$), and $0.546$ ($h = 5$), directly confirming Le Chatelier adjustment over time. At the baseline horizon $h = 3$, $1{,}697$ of $2{,}270$ active country--industry cells ($74.8\%$, covering $71.3\%$ of 2010 global gross output) satisfy our strict identification screen ($F_{\mathrm{cl}} \ge 10$ and positive first-stage pass-through $\hat{\pi} > 0$). Across these validated cells, the median elasticity is $\hat{\sigma}_{jk} = 0.500$ (interquartile range $[0.144, 0.863]$), with $81.1\%$ strictly below unity. Cells failing the first-stage screen (and ROW) fall back hierarchically to industry-pooled IV estimates $\hat{\sigma}_j$ (where $54$ of $56$ industries pass $F_{\mathrm{cl}} \ge 10$, with the remaining $2$ set to unity).
  \item \textbf{Horizon selection ($h = 3$):} Shorter horizons ($h = 1, 2$) exhibit residual short-run rigidity and deflator noise---yielding negative country estimates for Japan ($-1.93$ at $h=1$, $-0.12$ at $h=2$)---whereas $h = 5$ sacrifices time-series degrees of freedom and lowers gross-output coverage ($67.6\%$). The three-year horizon $h = 3$ achieves peak output coverage ($71.3\%$) and well-behaved positive national estimates across all major economies.
  \item \textbf{Distinct national complementarity characters:} Panel~B reveals a striking cross-country hierarchy in pooled national Tier~1 elasticities $\hat{\sigma}_k$ at $h = 3$. Advanced precision-manufacturing economies display intense input complementarity---Japan ($0.15$), the United States ($0.16$), France ($0.22$), the United Kingdom ($0.32$), and Germany ($0.33$)---followed by major emerging manufacturing hubs---Mexico ($0.38$), China ($0.41$), India ($0.55$), and Korea ($0.59$)---whereas small entrep\^{o}t and trading economies sit close to the Cobb--Douglas benchmark (e.g., the Netherlands at $0.97$).
\end{enumerate}

\subsection{Tier 2 and Tier 3 Estimation: Simultaneous 2SLS and Nested Structure Tests}
\label{sec:est_tier23}

Turning to international trade margins, let $s_{ik0,t} \equiv D_{ik,t} / (D_{ik,t} + M_{ik,t})$ and $s_{ik\ell,t} \equiv M_{ik\ell,t} / (D_{ik,t} + M_{ik,t})$ denote country $k$'s total expenditure shares on the domestic variety and on imports from partner $\ell \neq k$ for good $i$, and let $\tilde{s}_{ik\ell,t} \equiv s_{ik\ell,t} / (1 - s_{ik0,t})$ denote the conditional import share. Differencing the log demand equations for partner $\ell$ and domestic good $0$ eliminates the unobserved composite price $\Delta_h \ln c_{ik,t}$ identically and yields two algebraically equivalent simultaneous estimating equations:

\paragraph{1. Orthogonal Price Decomposition (Baseline)}
Adding and subtracting the U.S.-dollar import price index $\Delta_h \ln b_{ik,t}$ separates the exporter-level ($\ell$) and domestic--import ($k, t$) pricing margins orthogonally:
\begin{equation}
  \Delta_h \ln \frac{s_{ik\ell,t}}{s_{ik0,t}}
  = (1 - \eta_i)\underbrace{\bigl(\Delta_h \ln r_{i\ell,t} - \Delta_h \ln b_{ik,t}\bigr)}_{X_{1,ik\ell,t}}
  + (1 - \epsilon_i)\underbrace{\bigl(\Delta_h \ln b_{ik,t} - \Delta_h \ln r_{ik0,t}\bigr)}_{X_{2,ik,t}}
  + \phi_{ik} + \psi_{i\ell} + \delta_{it} + u_{ik\ell,t},
  \label{eq:est_t23_ortho}
\end{equation}
where $r_{ik0,t} \equiv e_{k,t}\, p_{ik,t}$ is the common-currency domestic producer price and $\phi_{ik}$, $\psi_{i\ell}$, and $\delta_{it}$ are industry-specific importer-trend, exporter-trend, and year fixed effects (absorbing country-specific structural globalization trends, secular quality upgrading, and global shocks).

\paragraph{2. Index-Free Nested Logit / \citet{berry1994estimating} Specification (Diagnostic)}
Substituting the conditional Tier~3 demand identity $\Delta_h \ln \tilde{s}_{ik\ell,t} = (1 - \eta_i)(\Delta_h \ln r_{i\ell,t} - \Delta_h \ln b_{ik,t})$ into \eqref{eq:est_t23_ortho} eliminates $\Delta_h \ln b_{ik,t}$ completely:
\begin{equation}
  \Delta_h \ln \frac{s_{ik\ell,t}}{s_{ik0,t}}
  = (1 - \epsilon_i)\bigl(\Delta_h \ln r_{i\ell,t} - \Delta_h \ln r_{ik0,t}\bigr)
  + \frac{\epsilon_i - \eta_i}{1 - \eta_i}\, \Delta_h \ln \tilde{s}_{ik\ell,t}
  + \phi_{ik} + \psi_{i\ell} + \delta_{it} + u_{ik\ell,t}.
  \label{eq:est_t23_berry}
\end{equation}
While \eqref{eq:est_t23_berry} avoids constructing $b_{ik,t}$ altogether, its second endogenous regressor $\Delta_h \ln \tilde{s}_{ik\ell,t}$ responds to exogenous price shifts in proportion to $(1 - \eta_i)$. Consequently, whenever short- to medium-run bilateral elasticities lie near unity ($\eta_i \approx 1$), the Berry specification is structurally prone to weak identification of the nested margin.

To address bilateral price endogeneity and measurement error in both \eqref{eq:est_t23_ortho} and \eqref{eq:est_t23_berry}, we exploit two orthogonal nominal exchange-rate instruments constructed from lagged conditional import shares $\tilde{s}_{ik\ell,t-h}$:
\begin{equation}
  Z_{1,ik\ell,t}^{\mathrm{FX}} \equiv \Delta_h \ln e_{\ell,t} - \overline{\Delta_h \ln e}_{ik,t}, \qquad
  Z_{2,ik,t}^{\mathrm{FX}} \equiv \overline{\Delta_h \ln e}_{ik,t} - \Delta_h \ln e_{k,t},
  \label{eq:iv_t23}
\end{equation}
where $\overline{\Delta_h \ln e}_{ik,t} \equiv \sum_{m \neq k} \tilde{s}_{ikm,t-h}\, \Delta_h \ln e_{m,t}$ is country $k$'s predetermined import-weighted partner exchange-rate change. The within-import instrument $Z_{1}^{\mathrm{FX}}$ shifts relative exporter prices to identify $\eta_i$, while the effective exchange-rate differential $Z_{2}^{\mathrm{FX}}$ shifts the aggregate import price relative to domestic prices to identify $\epsilon_i$. We estimate \eqref{eq:est_t23_ortho} by bilateral trade-weighted 2SLS (excluding China as an importer in the baseline to prevent its post-WTO accession import-share trend from confounding exchange-rate variation, though including China strengthens the results), compute two-way clustered standard errors by importer $k$ and exporter $\ell$, and evaluate joint instrument strength via \citet{sanderson2016weak} conditional first-stage $F$-statistics ($\text{SW-}F_1, \text{SW-}F_2$).

Table~\ref{tab:tier23_simultaneous} presents the simultaneous estimation results and formal tests of the single-tier Armington null hypothesis $H_0\!: \eta = \epsilon$:
\begin{enumerate}
  \item \textbf{Formal rejection of single-tier Armington in goods trade:} Under our baseline orthogonal specification (Panel~A, $h = 3$, SV-$b$), goods trade exhibits $\hat{\eta} = 0.879$ ($\mathrm{SE} = 0.150$, $\text{SW-}F_1 = 257.1$) versus $\hat{\epsilon} = 0.158$ ($\mathrm{SE} = 0.237$, $\text{SW-}F_2 = 148.5$), decisively rejecting $H_0\!: \eta = \epsilon$ ($t = +3.23$, $p = 0.001$; $t = +4.11$, $p < 0.001$ when China is included). Manufacturing yields an identical pattern ($\hat{\eta} = 0.851$ vs.\ $\hat{\epsilon} = 0.225$, $p = 0.009$), as does the all-56-industry pool ($\hat{\eta} = 0.738$ vs.\ $\hat{\epsilon} = 0.318$, $p = 0.023$). Thus, even within the short-to-medium-run complementarity regime, switching between foreign suppliers is statistically and economically easier than substituting domestic production for imports. By contrast, services display the opposite ordering at short horizons ($h = 1, 2$: $\hat{\eta} \approx 0.21$ vs.\ $\hat{\epsilon} \approx 0.86$--$0.89$, $p \le 0.030$; $h = 3$: $\hat{\eta} = 0.306$ vs.\ $\hat{\epsilon} = 0.796$, $p = 0.189$), consistent with relationship-specific regulatory and contractual lock-in in cross-border service suppliers.
  \item \textbf{Methodological validation of orthogonal 2SLS over \citet{berry1994estimating}:} Panel~B demonstrates two decisive empirical facts. First, the choice of import price aggregator---multi-input Sato--Vartia (SV-$b$) versus chained T\"{o}rnqvist (TQ-$b$)---changes no estimate by more than $0.001$. Second, although the index-free Berry estimator produces consistent point estimates (e.g., Goods $\hat{\eta} = 0.875$, $\hat{\epsilon} = 0.232$), its conditional first-stage $F$-statistic on the nested share term collapses to $\text{SW-}F_2 = 1.0$ at $h = 3$ (and $0.0$ at $h = 5$) exactly as predicted when $\eta \approx 1$. Orthogonal price decomposition \eqref{eq:est_t23_ortho} therefore provides the uniquely well-identified simultaneous estimator in the short-to-medium-run regime.
  \item \textbf{Industry-level resolution (50 of 56 industries):} Estimating \eqref{eq:est_t23_ortho} separately for each of the $56$ industries at $h = 3$, $50$ industries ($21/23$ goods and $29/33$ services) pass both $\text{SW-}F_1 \ge 10$ and $\text{SW-}F_2 \ge 10$, with median goods elasticities $\hat{\eta}_i = 0.869$ and $\hat{\epsilon}_i = 0.010$ (median services elasticities $\hat{\eta}_i = 0.097$ and $\hat{\epsilon}_i = 0.784$). The $6$ industries failing the joint weak-IV threshold (mining \texttt{B}, coke/refined petroleum \texttt{C19}, postal \texttt{H53}, auxiliary finance \texttt{K66}, and non-traded \texttt{T}, \texttt{U}) are assigned the corresponding simultaneous group estimates (Goods or Services). This 50-industry simultaneous 2SLS system constitutes our unified baseline Armington calibration.
\end{enumerate}

\subsection{Microeconomic TFP Volatility and Independence Audit}
\label{sec:est_vol}

To measure sectoral productivity shocks $z_{jk,t}$ without imposing a specific functional form on Tier~1 curvature, we compute annual chained T\"{o}rnqvist dual TFP growth for every continuously active country--industry cell $(j, k)$ across the $43$ countries:
\begin{equation}
  \Delta \ln z_{jk,t}
  = \sum_{i=1}^{N} \frac{s_{ijk,t} + s_{ijk,t-1}}{2}\, \Delta \ln \!\left(\frac{c_{ik,t}}{p_{0k,t}}\right)
  - \Delta \ln \!\left(\frac{p_{jk,t}}{p_{0k,t}}\right).
  \label{eq:dual_tfp}
\end{equation}
Cumulating \eqref{eq:dual_tfp} into log levels $\ln z_{jk,t}$, we fit a cell-specific $\mathrm{AR}(1)$ process, $\ln z_{jk,t} = \iota_{jk} + \rho_{jk} \ln z_{jk,t-1} + u_{jk,t}^{z}$, across all $2{,}260$ continuously active cells and extract the degrees-of-freedom-adjusted innovation standard deviation $\hat{\tau}_{jk} = \sqrt{ \sum_{t=2}^{T} (\hat{u}_{jk,t}^{z})^2 / (T - 3) }$. Across the $2{,}260$ cells, the median volatility is $\hat{\tau}_{jk} = 0.0269$ ($2.69\%$ per annum). To prevent extreme single-year deflator anomalies in small sectors from distorting global tail statistics, we winsorize $\hat{\tau}_{jk}$ at the $99$th percentile ($0.2370$); missing cells and ROW are imputed using the cross-country median of the corresponding industry $j$.

Finally, we audit our independent-shock assumption $\ln z_{jk} \sim \mathcal{N}(0, \hat{\tau}_{jk}^2)$ directly in the empirical innovation panel $\{\hat{u}_{jk,t}^{z}\}$. Pairwise innovation correlations are remarkably close to zero along both network dimensions: the median correlation across countries within the same industry is $+0.054$, and the median correlation across industries within the same country is $+0.060$. This near-orthogonality empirically validates modeling sectoral productivity innovations as independent draws while tracing aggregate comovement and tail risk to endogenous propagation through the three-tier production network.

\section{Baseline GVC versus Pure LVC: Tail Shielding and Mean Sinking Bifurcation}
\label{sec:baseline_gvc_lvc}

We now evaluate the macroeconomic consequences of international production sharing by comparing the calibrated 2010 global value chain (\texttt{Baseline\_GVC}, $\boldsymbol{\theta} = \mathbf{0}$) against the primarity-preserving domestic benchmark (\texttt{Pure\_LVC}) defined in \eqref{eq:pure_lvc}. All counterfactuals use our unified $h = 3$ baseline calibration---country-by-industry Tier~1 elasticities $\hat{\sigma}_{jk}$ and $50$-industry simultaneous 2SLS Armington elasticities $(\hat{\eta}_i, \hat{\epsilon}_i)$---combined with independent sectoral TFP innovations $\ln z_{jk} \sim \mathcal{N}(0, \hat{\tau}_{jk}^2)$. To eliminate first-order Monte Carlo sampling noise when measuring small second-order curvature effects, we draw $N_{\mathrm{sim}} = 2{,}000$ antithetic shock realizations ($1{,}000$ paired $\pm \mathbf{Z}$ vectors) and solve the exact nonlinear fixed-point system \eqref{eq:fixed_point} to an $l_\infty$-tolerance of $10^{-10}$ for every draw. Under this antithetic design, the Cobb--Douglas Mean Sinking benchmark is recovered to exact numerical zero ($\mathrm{MS}_k^{\mathrm{CD}} = 0.0000\%$) in both regimes.

\subsection{Global Aggregates and Universal Volatility and Tail Shielding}
\label{sec:tail_shielding}

\begin{figure}[p]
  \centering
  \includegraphics[width=0.95\linewidth]{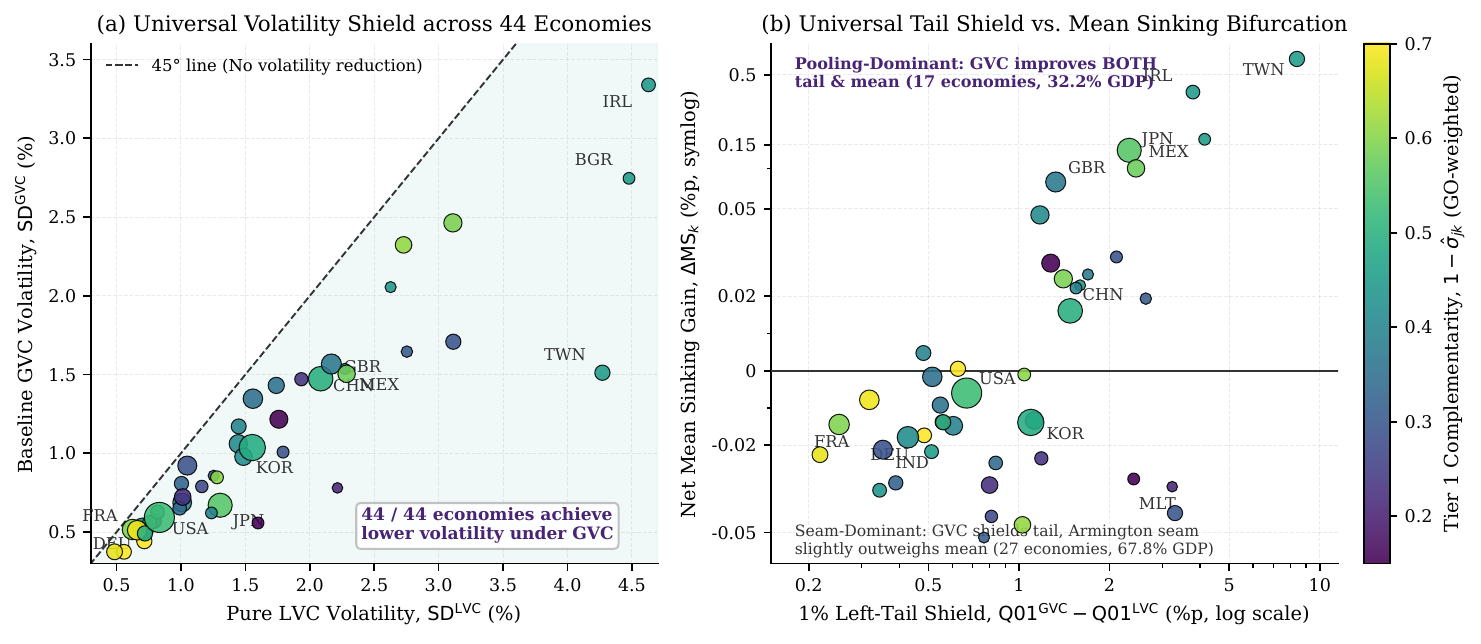}
  \caption{Universal Volatility and Left-Tail Shielding versus Mean Sinking Bifurcation across All 44 Economies. \textit{Notes}: Panel~(a) plots Baseline GVC aggregate TFP volatility ($\mathrm{SD}_k^{\mathrm{GVC}}$) against Pure LVC volatility ($\mathrm{SD}_k^{\mathrm{LVC}}$); all $44/44$ economies lie strictly below the $45^\circ$ line. Panel~(b) plots the net Mean Sinking gain ($\Delta\mathrm{MS}_k$, symmetric-log vertical axis) against the $1\%$ left-tail shield ($\mathrm{Q01}_k^{\mathrm{GVC}} - \mathrm{Q01}_k^{\mathrm{LVC}} > 0$, log horizontal axis), separating the $17$ Pooling-Dominant economies ($32.2\%$ of world GDP) from the $27$ Seam-Dominant economies ($67.8\%$ of world GDP). Marker area is proportional to 2010 GDP share, and color shading indicates gross-output-weighted Tier~1 complementarity ($1 - \hat{\sigma}_{jk}$).}
  \label{fig:bifurcation}
\end{figure}

Table~\ref{tab:tier_decomp} reports the GDP-weighted global aggregates and country-level results for ten major economies, while Figure~\ref{fig:bifurcation} displays the full cross-section of all $44$ economies. Our first core finding is that international production sharing provides a \emph{universal shield} against both aggregate volatility and severe left-tail contractions.

At the world GDP-weighted level, replacing global value chains with \texttt{Pure\_LVC} increases aggregate productivity volatility $\mathrm{SD}$ by $43.7\%$, from $0.943\%$ to $1.355\%$, and deepens the $1\%$ left-tail crash $\mathrm{Q01}$ by $1.08$ percentage points, from $-2.315\%$ to $-3.393\%$. Crucially, a substantial portion of this left-tail deterioration reflects nonlinear complementarity rather than purely linear variance concentration: even within \texttt{Pure\_LVC}, moving from Cobb--Douglas technologies ($\mathrm{Q01}^{\mathrm{LVC,CD}} = -3.073\%$) to empirical Tier~1 CES complementarity ($\mathrm{Q01}^{\mathrm{LVC}} = -3.393\%$) widens the global $1\%$ crash by an additional $0.32$ percentage points because severe domestic sectoral bottlenecks cannot be substituted away. Across the global average, GVC integration also improves expected aggregate productivity, reducing Mean Sinking from $-0.0938\%$ under \texttt{Pure\_LVC} to $-0.0764\%$ under \texttt{Baseline\_GVC} (a net gain of $\Delta \mathrm{MS} = +0.0174$ percentage points).

The risk-shielding role of global value chains holds without exception across countries. As shown in Figure~\ref{fig:bifurcation}(a), all $44$ of $44$ economies lie strictly below the $45^\circ$ line ($\mathrm{SD}_k^{\mathrm{GVC}} < \mathrm{SD}_k^{\mathrm{LVC}}$), and Figure~\ref{fig:bifurcation}(b) confirms that every economy achieves strictly positive left-tail protection ($\mathrm{Q01}_k^{\mathrm{GVC}} - \mathrm{Q01}_k^{\mathrm{LVC}} > 0$). Because empirical sectoral TFP innovations are nearly orthogonal across countries (Section~\ref{sec:est_vol}), sourcing intermediate inputs through international portfolios diversifies idiosyncratic domestic shocks before they propagate into final goods prices.

\begin{figure}[p]
  \centering
  \includegraphics[width=0.90\linewidth]{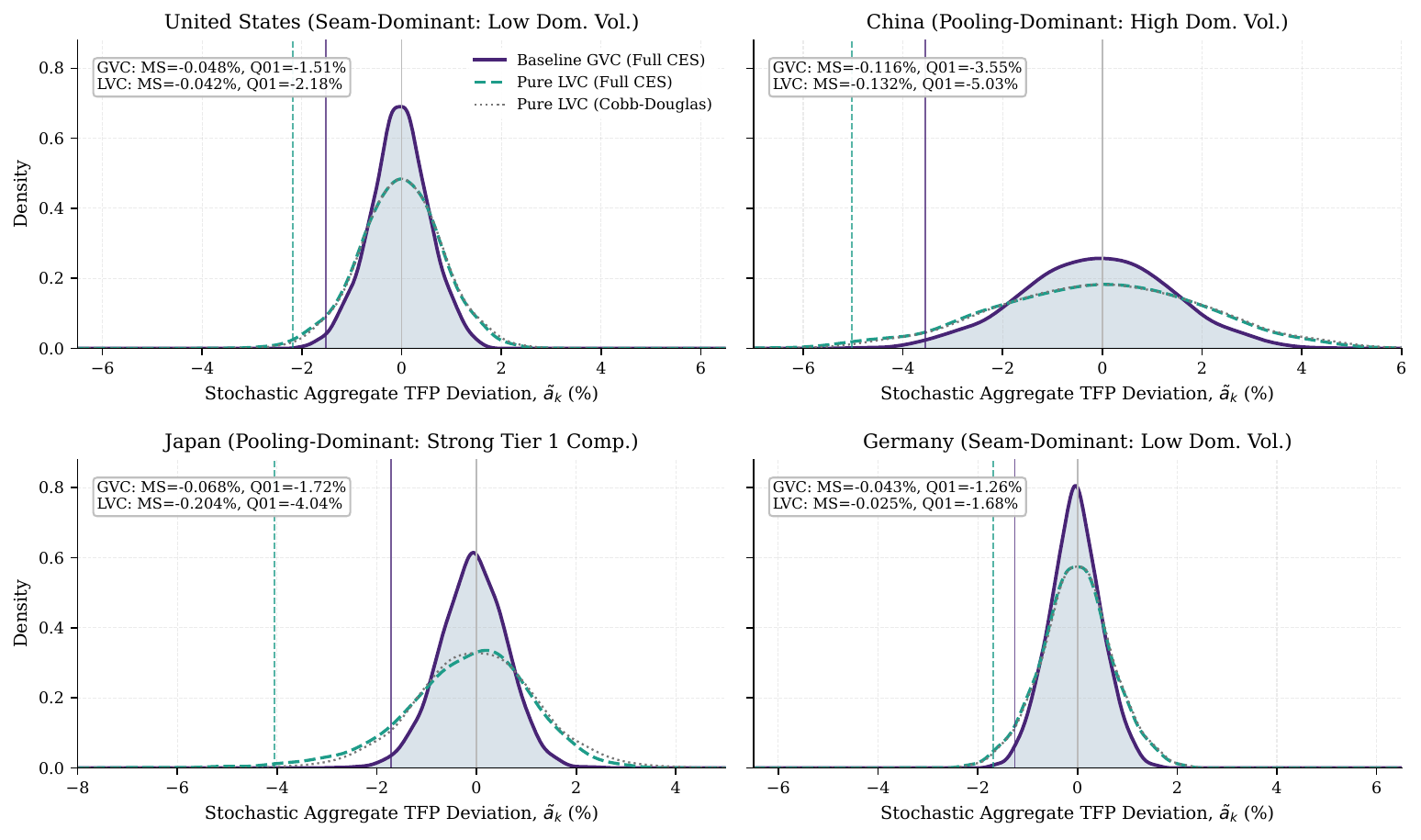}
  \caption{Stochastic Aggregate TFP Distributions ($\tilde{a}_k$) for Four Major Economies: Baseline GVC versus Pure LVC. \textit{Notes}: Kernel density estimates of $\tilde{a}_k$ under Baseline GVC (solid dark curve), Pure LVC with empirical CES elasticities (dashed curve), and Pure LVC under Cobb--Douglas technologies (dotted curve), plotted on identical horizontal spans ($13.0\%$) and vertical density scales so that geometric probability areas are directly comparable across panels. Vertical lines mark the $1\%$ left-tail quantile ($\mathrm{Q01}_k$) for Baseline GVC (solid) and Pure LVC (dashed).}
  \label{fig:tail_dist}
\end{figure}

Figure~\ref{fig:tail_dist} illustrates the full stochastic distributions of $\tilde{a}_k$ for four major economies on a common probability-density scale. In every case, \texttt{Baseline\_GVC} compresses the dispersion of aggregate TFP and truncates the extreme left tail relative to \texttt{Pure\_LVC}:
\begin{itemize}
  \item In low-volatility advanced economies, GVC integration narrows an already tight distribution, improving $\mathrm{Q01}$ from $-2.18\%$ to $-1.51\%$ ($+0.67\%\text{p}$) in the United States and from $-1.68\%$ to $-1.26\%$ ($+0.42\%\text{p}$) in Germany.
  \item In China, where domestic microeconomic volatility is substantially higher, international sourcing reduces the $1\%$ left-tail crash from $-5.03\%$ to $-3.55\%$ ($+1.48\%\text{p}$).
  \item In Japan, where extreme Tier~1 complementarity ($\hat{\sigma}_{\mathrm{JPN}} = 0.15$) generates pronounced left skewness under autarky (visible as the long left tail of \texttt{Pure\_LVC} relative to Cobb--Douglas), GVC diversification shields the $1\%$ tail by $2.32$ percentage points (from $-4.04\%$ to $-1.72\%$) and simultaneously cuts Mean Sinking by two-thirds (from $-0.204\%$ to $-0.068\%$).
\end{itemize}

\subsection{Exact Tier Decomposition and the Dominance of the Tier 2 Seam}
\label{sec:tier_decomp_results}

To uncover where macroeconomic impedance originates inside the three-tier network, we apply the exact additive decomposition \eqref{eq:decomp_level} to \texttt{Baseline\_GVC}. Across the world GDP-weighted average, total Mean Sinking of $-0.0764\%$ decomposes cleanly into four components:
\begin{equation}
  \underbrace{-0.0764\%}_{\mathrm{MS}^{\mathrm{GVC}}}
  = \underbrace{-0.0485\%}_{\mathrm{MS}^{\mathrm{T1}}\; (63.5\%)}
  + \underbrace{-0.0201\%}_{\mathrm{MS}^{\mathrm{T2}}\; (26.3\%)}
  + \underbrace{-0.0074\%}_{\mathrm{MS}^{\mathrm{T3}}\; (9.7\%)}
  + \underbrace{-0.0003\%}_{\mathrm{Inter.}\; (0.4\%)}.
  \label{eq:world_decomp_numbers}
\end{equation}
Two structural conclusions follow immediately from \eqref{eq:world_decomp_numbers} and Figure~\ref{fig:tier_decomp}(a). First, cross-tier curvature interactions are virtually negligible ($0.4\%$ of total impedance; components sum to totals up to rounding) at zero tariffs, confirming that the three tiers act as nearly separable second-order impedance layers in the baseline equilibrium. Second, while domestic production complementarity at Tier~1 accounts for roughly two-thirds ($63.5\%$) of global Mean Sinking, the remaining international Armington drag ($-0.0275\%$) is overwhelmingly concentrated at \emph{Tier~2 rather than Tier~3}: the domestic-versus-import seam generates $73.1\%$ of all Armington-induced impedance ($-0.0201\%$), nearly three times the contribution of cross-border supplier switching at Tier~3 ($-0.0074\%$, or $26.9\%$).

This asymmetry follows directly from our simultaneous 2SLS estimates in Section~\ref{sec:est_tier23} and the second-order Jensen formula \eqref{eq:jensen_ces}. In goods trade, domestic and imported intermediates are strong gross complements ($\hat{\epsilon} = 0.158$ pooled; median $0.010$ across validated goods industries), whereas competing foreign export sources are much closer to Cobb--Douglas ($\hat{\eta} = 0.879$ pooled; median $0.869$). Every unit of relative price variance $\Var(x_{ik} - \ln b_{ik})$ across the domestic--import boundary is therefore amplified by a large curvature weight $(1 - \hat{\epsilon}_i)/2$, whereas price dispersion among foreign suppliers faces a much smaller curvature weight $(1 - \hat{\eta}_i)/2$.

Applying the net GVC--LVC identity \eqref{eq:decomp_net} to the world average exposes the exact tug-of-war governing expected aggregate productivity:
\begin{equation}
  \underbrace{+0.0174\%\text{p}}_{\Delta \mathrm{MS}}
  = \underbrace{+0.0453\%\text{p}}_{\mathrm{Pool}^{\mathrm{T1}}}
  \;-\; \underbrace{0.0201\%\text{p}}_{|\mathrm{Drag}^{\mathrm{T2}}|}
  \;-\; \underbrace{0.0074\%\text{p}}_{|\mathrm{Drag}^{\mathrm{T3}}|}
  \;-\; \underbrace{0.0003\%\text{p}}_{|\mathrm{Inter.}|}.
  \label{eq:world_net_numbers}
\end{equation}
International diversification lowers the variance of composite intermediate prices entering Tier~1, delivering a global risk-pooling benefit of $+0.0453$ percentage points ($\mathrm{MS}^{\mathrm{T1,GVC}} - \mathrm{MS}^{\mathrm{LVC}}$). However, creating cross-border supply links simultaneously introduces complementary Armington seams totaling $-0.0275$ percentage points, offsetting roughly three-fifths of the Tier~1 pooling gain at the global level and leaving a modest positive net Mean Sinking gain of $+0.0174$ percentage points.

\subsection{Cross-Country Bifurcation: Pooling-Dominant versus Seam-Dominant Economies}
\label{sec:bifurcation}

\begin{figure}[p]
  \centering
  \includegraphics[width=0.95\linewidth]{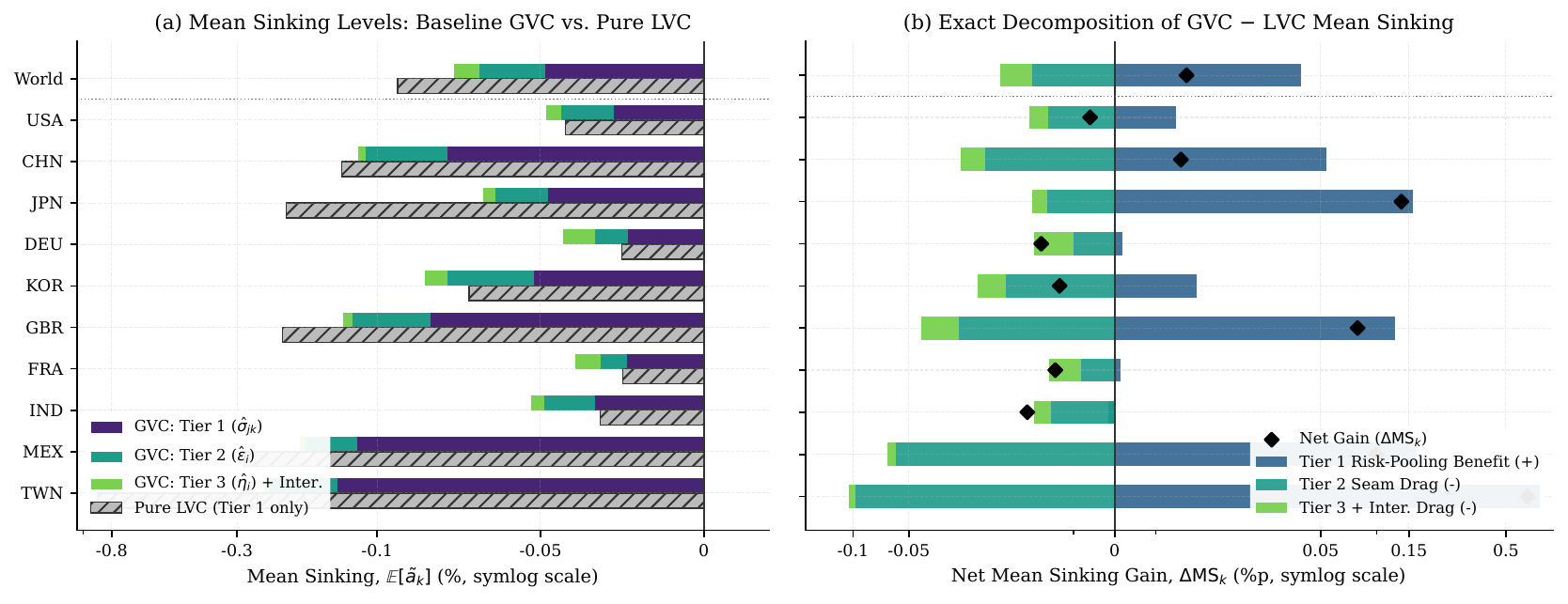}
  \caption{Mean Sinking Levels and Exact Tier Decomposition across Major Economies. \textit{Notes}: Panel~(a) compares Baseline GVC Mean Sinking ($\mathbb{E}[\tilde{a}_k]$, decomposed additively into Tier~1 $\hat{\sigma}_{jk}$, Tier~2 $\hat{\epsilon}_i$, and Tier~3 $\hat{\eta}_i$ plus cross-tier interaction) against the primarity-preserving Pure LVC benchmark on a symmetric-log horizontal scale. Panel~(b) decomposes the net GVC--LVC gain, $\Delta\mathrm{MS}_k \equiv \mathrm{MS}_k^{\mathrm{GVC}} - \mathrm{MS}_k^{\mathrm{LVC}}$ (black diamonds), into the Tier~1 risk-pooling benefit (positive) and Armington seam drag at Tiers~2 and~3 (negative). All statistics are computed from $N_{\mathrm{sim}} = 2{,}000$ antithetic draws under the unified $h=3$ baseline calibration.}
  \label{fig:tier_decomp}
\end{figure}

While the volatility and left-tail benefits of GVC integration are universal ($44/44$ economies), the balance between $\mathrm{Pool}_k^{\mathrm{T1}}$ and $|\mathrm{Drag}_k^{\mathrm{T2}} + \mathrm{Drag}_k^{\mathrm{T3}}|$ in \eqref{eq:decomp_net} bifurcates the world economy into two sharply delineated regimes in expected productivity (Figure~\ref{fig:tier_decomp}(b) and Figure~\ref{fig:bifurcation}(b)):

\begin{enumerate}
  \item \textbf{Pooling-Dominant Economies ($\Delta \mathrm{MS}_k \ge 0$):} Seventeen of the $44$ economies, accounting for $32.2\%$ of world GDP, improve \emph{both} left-tail safety and expected productivity under \texttt{Baseline\_GVC}. Prominent members include Japan ($\Delta \mathrm{MS} = +0.1365\%\text{p}$), China ($+0.0161\%\text{p}$), the United Kingdom ($+0.0792\%\text{p}$), Mexico ($+0.1001\%\text{p}$), and Taiwan ($+0.6550\%\text{p}$; Table~\ref{tab:tier_decomp}). As Figure~\ref{fig:tier_decomp}(b) makes transparent, these countries enjoy large Tier~1 risk-pooling benefits because either their domestic production technologies exhibit intense input complementarity (e.g., Japan) or their autarkic sectoral volatility is elevated (e.g., China, Mexico, and Taiwan), so smoothing intermediate input prices via foreign procurement yields a large second-order payoff that decisively outweighs Tier~2 and Tier~3 seam drag.

  \item \textbf{Seam-Dominant Economies ($\Delta \mathrm{MS}_k < 0$):} The remaining $27$ economies, representing $67.8\%$ of world GDP, experience a slight short-to-medium-run trade-off in which GVC integration delivers substantial left-tail shielding while cross-border Armington drag marginally outweighs Tier~1 risk pooling in expectation. Crucially, Seam-Dominant economies emerge from two distinct structural archetypes:
  \begin{itemize}
    \item \emph{Low-volatility major economies}---including the United States ($\Delta \mathrm{MS} = -0.0060\%\text{p}$: $-0.0484\%$ under GVC vs.\ $-0.0424\%$ under LVC), Germany ($-0.0179\%\text{p}$: $-0.0430\%$ vs.\ $-0.0251\%$), France ($-0.0144\%\text{p}$), and India ($-0.0212\%\text{p}$). Because their domestic economies already exhibit among the lowest autarkic volatilities in the world, the marginal scope for Tier~1 variance reduction is narrow, allowing modest Tier~2/3 seam drag to tip $\Delta \mathrm{MS}_k$ slightly below zero even as left-tail risk falls substantially.
    \item \emph{Import-intensive, low-complementarity open hubs}---primarily small, highly open European manufacturing and entrep\^{o}t economies. Here, exceptionally high imported intermediate input shares magnify Tier~2 and Tier~3 seam drag, while weaker domestic Tier~1 complementarity ($1 - \hat{\sigma}_{jk}$ closer to zero) limits the compensating Tier~1 pooling benefit.
  \end{itemize}
\end{enumerate}

Table~\ref{tab:cross_section} formalizes these structural mechanisms across the $43$ individual WIOD economies (excluding ROW) by comparing regime medians and reporting Spearman rank correlations against $\Delta \mathrm{MS}_k$, $\mathrm{Pool}_k^{\mathrm{T1}}$, and total Armington drag ($\mathrm{Drag}_k^{\mathrm{T2}} + \mathrm{Drag}_k^{\mathrm{T3}}$). The cross-sectional evidence confirms the exact anatomy predicted by \eqref{eq:jensen_ces} and \eqref{eq:decomp_net}: autarkic volatility ($\mathrm{SD}_k^{\mathrm{LVC}}$) and gross-output-weighted microeconomic volatility ($\hat{\tau}_{jk}$) strongly drive the Tier~1 risk-pooling benefit $\mathrm{Pool}_k^{\mathrm{T1}}$, whereas higher imported intermediate shares systematically deepen Armington seam drag. Consequently, whether international sourcing improves short-to-medium-run expected productivity hinges on a country's domestic shock exposure and Tier~1 complementarity relative to its reliance on complementary cross-border seams---a trade-off that turns unambiguously negative for all economies once trade fragmentation raises tariffs, as we demonstrate next.
\section{Counterfactual Trade Fragmentation: Double Jeopardy and Tariff Overshooting}
\label{sec:fragmentation}

Complete domestic localization (\texttt{Pure\_LVC}) represents a limiting benchmark in which all cross-border supply links are eliminated and replaced by domestic capacity. In practice, contemporary geoeconomic fragmentation rarely takes the form of instant autarky; instead, it operates through escalating tariffs, export controls, and non-tariff barriers (NTBs) imposed across geopolitical or regional blocs while international supply chains remain partially intact. In this section, we simulate bilateral tariff escalations across $\theta \in [0\%, 200\%]$ to evaluate how trade fragmentation reconfigures the global production network and reshapes both deterministic productivity levels and stochastic macroeconomic impedance.

\subsection{Fragmentation Scenarios and Continuous Tariff Escalation}
\label{sec:frag_scenarios}

We consider two stylized fragmentation architectures, parameterized by a uniform ad valorem tariff (or tariff-equivalent NTB) rate $\theta \ge 0$ applied symmetrically to all intermediate and final-goods trade crossing designated bloc boundaries ($\theta_{ik\ell} = \theta$ for $(k, \ell) \in \mathcal{L}$ and $\theta_{ik\ell} = 0$ otherwise):

\begin{enumerate}
  \item \textbf{Geopolitical Decoupling (\texttt{Decoupling}):} Trade barriers are erected bilaterally between a Western bloc (the United States, Canada, Australia, Japan, Korea, Taiwan, Switzerland, Norway, and the EU-$28$) and an Eastern bloc comprising China and Russia, while trade with and among non-aligned economies (e.g., India, Brazil, Mexico, Indonesia, Turkey, and ROW) remains tariff-free.
  \item \textbf{Three-Bloc Regionalization (\texttt{Regional Blocs}):} The global economy fragments into three regional trading zones---the Americas (United States, Canada, Mexico, Brazil), Europe (EU-$28$, Switzerland, Norway, Turkey), and Asia-Pacific (Australia, China, Indonesia, India, Japan, Korea, Taiwan)---with uniform barriers $\theta$ imposed on all inter-bloc trade (and on links involving non-bloc economies such as Russia and ROW).
\end{enumerate}

For each scenario, we solve the exact nonlinear equilibrium across eight grid points, $\theta \in \{0\%, 10\%, 25\%, 50\%, 75\%, 100\%, 150\%, 200\%\}$, using the same $N_{\mathrm{sim}} = 2{,}000$ antithetic draws as in Section~\ref{sec:baseline_gvc_lvc}. Because Proposition~\ref{prop:contraction} guarantees geometric convergence from any starting point inside the viability box, we warm-start each tariff increment from the deterministic equilibrium of the preceding rate; every simulation converges to an $l_\infty$-tolerance below $10^{-10}$ within $48$--$54$ iterations.

\subsection{Nonlinear Amplification of Deterministic Level Losses}
\label{sec:det_amplification}

Figure~\ref{fig:tariff_regimes}(a) compares country-level deterministic productivity losses $\Delta \bar{a}_k(\theta) \equiv \bar{a}_k(\theta) - \bar{a}_k(0)$ at $\theta = 50\%$, and Figure~\ref{fig:tariff_sweep}(a) traces world GDP-weighted losses across the entire sweep $\theta \in [0\%, 200\%]$ alongside the Cobb--Douglas benchmark.

At $\theta = 50\%$, world deterministic TFP falls by $-1.411\%$ under \texttt{Decoupling} and by $-7.617\%$ under \texttt{Regional Blocs}---more than five times as severe because three-bloc regionalization disrupts inter-regional linkages across all major industrial corridors simultaneously. More importantly, comparing the solid empirical CES curves against the dashed Cobb--Douglas benchmarks in Figure~\ref{fig:tariff_sweep}(a) reveals strong \emph{nonlinear loss amplification}:
\begin{itemize}
  \item Under \texttt{Regional Blocs}, world deterministic losses escalate from $-1.648\%$ at $\theta = 10\%$ and $-3.990\%$ at $\theta = 25\%$ to $-7.617\%$ at $\theta = 50\%$, $-14.154\%$ at $\theta = 100\%$, $-20.064\%$ at $\theta = 150\%$, and $-25.565\%$ at $\theta = 200\%$.
  \item Relative to the log-linear Cobb--Douglas benchmark (where expenditure shares remain frozen at baseline values), structural complementarity amplifies deterministic losses by $+20.9\%$ at $\theta = 100\%$ ($-14.15\%$ vs.\ $-11.70\%$) and by $+37.8\%$ at $\theta = 200\%$ ($-25.56\%$ vs.\ $-18.55\%$).
  \item A parallel, though smaller-scale, amplification emerges under \texttt{Decoupling}, where world deterministic losses grow from $-0.316\%$ ($\theta = 10\%$) to $-2.527\%$ ($\theta = 100\%$) and $-4.298\%$ ($\theta = 200\%$).
\end{itemize}

This accelerating gap is the direct quantitative manifestation of the envelope identity \eqref{eq:det_envelope}, $\partial \bar{a}_k(\theta) / \partial \ln(1 + \theta) = -\tilde{s}_k^{\mathcal{L}}(\theta)$. Because goods trade and intermediate production exhibit strong short-to-medium-run gross complementarity ($\hat{\sigma}_{jk}, \hat{\epsilon}_i, \hat{\eta}_i < 1$), firms cannot easily substitute away from tariffed suppliers or import-intensive intermediate bundles. As $\theta$ rises, nominal expenditure shares on tariff-exposed supply paths $\tilde{s}_k^{\mathcal{L}}(\theta)$ swell endogenously rather than shrinking, causing the marginal welfare cost of each additional tariff increment to grow rather than diminish.

\subsection{Endogenous Cost-Share Swelling as the Engine of Stochastic Impedance}
\label{sec:endo_swelling}

Trade fragmentation does not stop at lowering the deterministic level $\bar{a}_k(\theta)$; it simultaneously degrades the stochastic operating environment of the global economy, generating a \emph{double jeopardy}. Under \texttt{Regional Blocs} at $\theta = 50\%$, world GDP-weighted Mean Sinking worsens from $-0.0764\%$ to $-0.0847\%$, an incremental impedance loss of $\Delta \mathrm{MS}^{\mathrm{Reg50}} = -0.0084$ percentage points (an $11\%$ increase in baseline stochastic impedance), while under \texttt{Decoupling} at $\theta = 50\%$ it worsens more modestly to $-0.0780\%$ ($\Delta \mathrm{MS}^{\mathrm{Dec50}} = -0.0016$ percentage points).

\begin{figure}[p]
  \centering
  \includegraphics[width=0.95\linewidth]{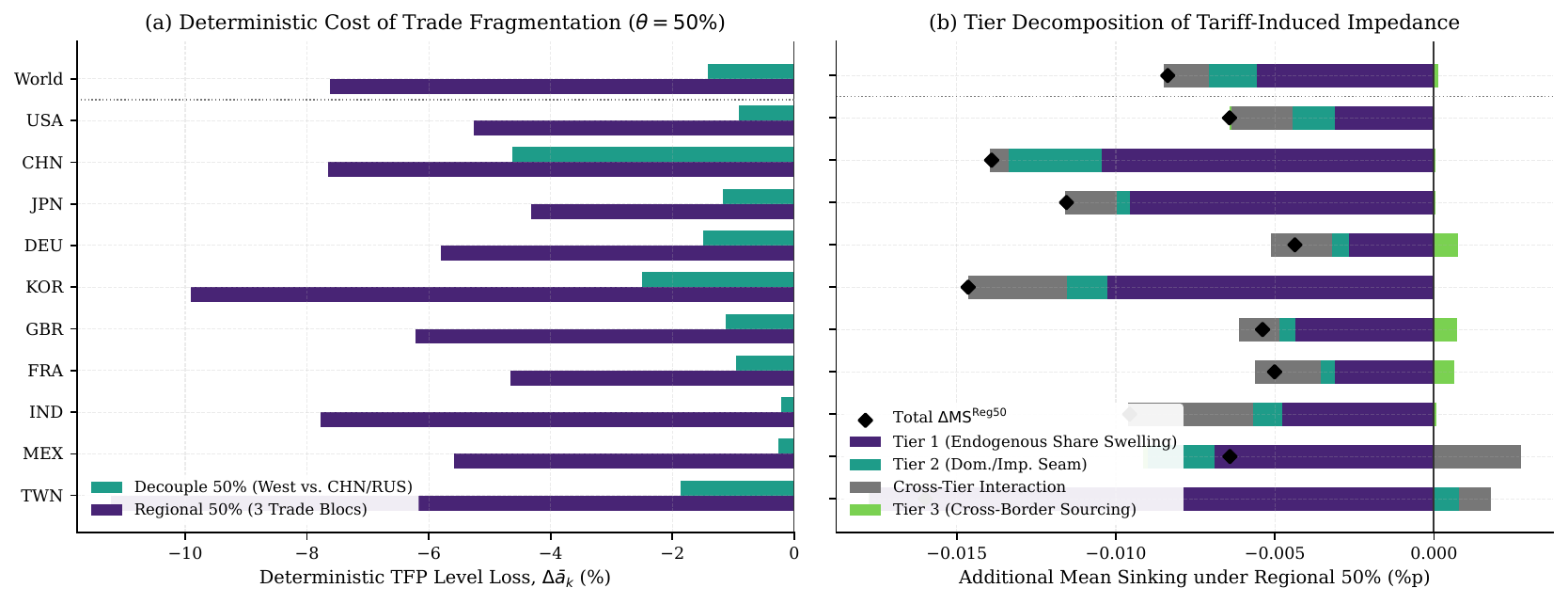}
  \caption{Double Jeopardy of Trade Fragmentation at $\theta = 50\%$: Deterministic Level Losses and Tier Decomposition of Additional Mean Sinking. \textit{Notes}: Panel~(a) reports deterministic aggregate TFP level losses ($\Delta\bar{a}_k$) under bilateral decoupling (West vs.\ China/Russia) and three-bloc regionalization (Americas, Europe, and Asia-Pacific) at a uniform $50\%$ ad valorem trade barrier. Panel~(b) decomposes the incremental stochastic Mean Sinking under Regional~$50\%$ ($\Delta\mathrm{MS}_k^{\mathrm{Reg50}} \equiv \mathrm{MS}_k^{\mathrm{Reg50}} - \mathrm{MS}_k^{\mathrm{GVC}}$, black diamonds) into Tier~1 (endogenous cost-share swelling), Tier~2, Tier~3, and cross-tier interactions.}
  \label{fig:tariff_regimes}
\end{figure}

A natural prior is that tariff-induced stochastic impedance should originate directly at the border---namely, inside the Tier~2 and Tier~3 Armington aggregators where the tariffs $\theta_{ik\ell}$ enter. Applying our exact tier decomposition \eqref{eq:decomp_tariff} to \texttt{Regional Blocs} at $\theta = 50\%$ overturns this prior decisively (Figure~\ref{fig:tariff_regimes}(b)):
\begin{equation}
  \underbrace{-0.0084\%\text{p}}_{\Delta \mathrm{MS}^{\mathrm{Reg50}}}
  = \underbrace{-0.0056\%\text{p}}_{\Delta \mathrm{MS}^{\mathrm{T1}}\; (66.7\%)}
  + \underbrace{-0.0016\%\text{p}}_{\Delta \mathrm{MS}^{\mathrm{T2}}\; (19.0\%)}
  + \underbrace{+0.0001\%\text{p}}_{\Delta \mathrm{MS}^{\mathrm{T3}}\; (-1.2\%)}
  + \underbrace{-0.0013\%\text{p}}_{\Delta \mathrm{Inter.}\; (15.5\%)}.
  \label{eq:reg50_decomp_numbers}
\end{equation}
Remarkably, two-thirds ($66.7\%$) of the tariff-induced rise in Mean Sinking arises \emph{solely through Tier~1}---even when Armington elasticities at Tiers~2 and~3 are held at Cobb--Douglas---while Tier~2 accounts for $19.0\%$, cross-tier curvature interactions add $15.5\%$, and Tier~3 alone contributes essentially zero ($+0.0001\%\text{p}$).

The mechanism behind \eqref{eq:reg50_decomp_numbers} is \emph{endogenous global value chain reconfiguration} inside the domestic production function \eqref{eq:endo_t1}. Even though tariffs are levied strictly on cross-border links at Tier~3, higher landed import prices $b_{ik}(\theta)$ pass into composite intermediate prices $c_{ijk}(\theta)$ in proportion to each input's import intensity. Inside a complementary Tier~1 technology ($\sigma_{jk} < 1$), industries cannot substitute domestic primary factors or less-exposed domestic intermediates for these costlier import-intensive bundles. By Shephard's lemma \eqref{eq:endo_t1}, two reinforcing shifts occur endogenously:
\begin{enumerate}
  \item \textbf{Swelling of intermediate shares and compression of primarity:} Equilibrium cost shares $\tilde{\gamma}_{ijk}(\theta)$ expand on tariff-inflated intermediate inputs while domestic primarity $\tilde{\alpha}_{jk}(\theta)$ shrinks. By Proposition~\ref{prop:contraction}, compressing $\tilde{\alpha}_{jk}(\theta)$ pushes the network's local contraction factor $1 - \tilde{\alpha}_{jk}(\theta)$ closer to unity, intensifying indirect price-feedback loops across the entire production matrix.
  \item \textbf{Amplification of second-order curvature:} Because the inflated intermediate shares $\tilde{\gamma}_{ijk}(\theta)$ carry both higher relative price dispersion and larger curvature weights in \eqref{eq:jensen_ces}, every sectoral TFP shock produces deeper second-order Jensen impedance inside Tier~1.
\end{enumerate}
As Figure~\ref{fig:tariff_regimes}(b) shows, this Tier~1 endogenous share-swelling channel dominates the tariff-induced impedance across virtually all major economies---especially in highly integrated, strongly complementary manufacturing hubs such as China, Japan, Korea, and Taiwan (Table~\ref{tab:tier_decomp}). By contrast, in a conventional model with Cobb--Douglas production at Tier~1 ($\sigma_{jk} = 1$), intermediate cost shares $\tilde{\gamma}_{ijk}$ are invariant to tariffs and this dominant $66.7\%$ transmission channel disappears completely.

\subsection{Tariff Overshooting and Asymmetric Tail Deterioration}
\label{sec:overshooting}

\begin{figure}[p]
  \centering
  \includegraphics[width=0.90\linewidth]{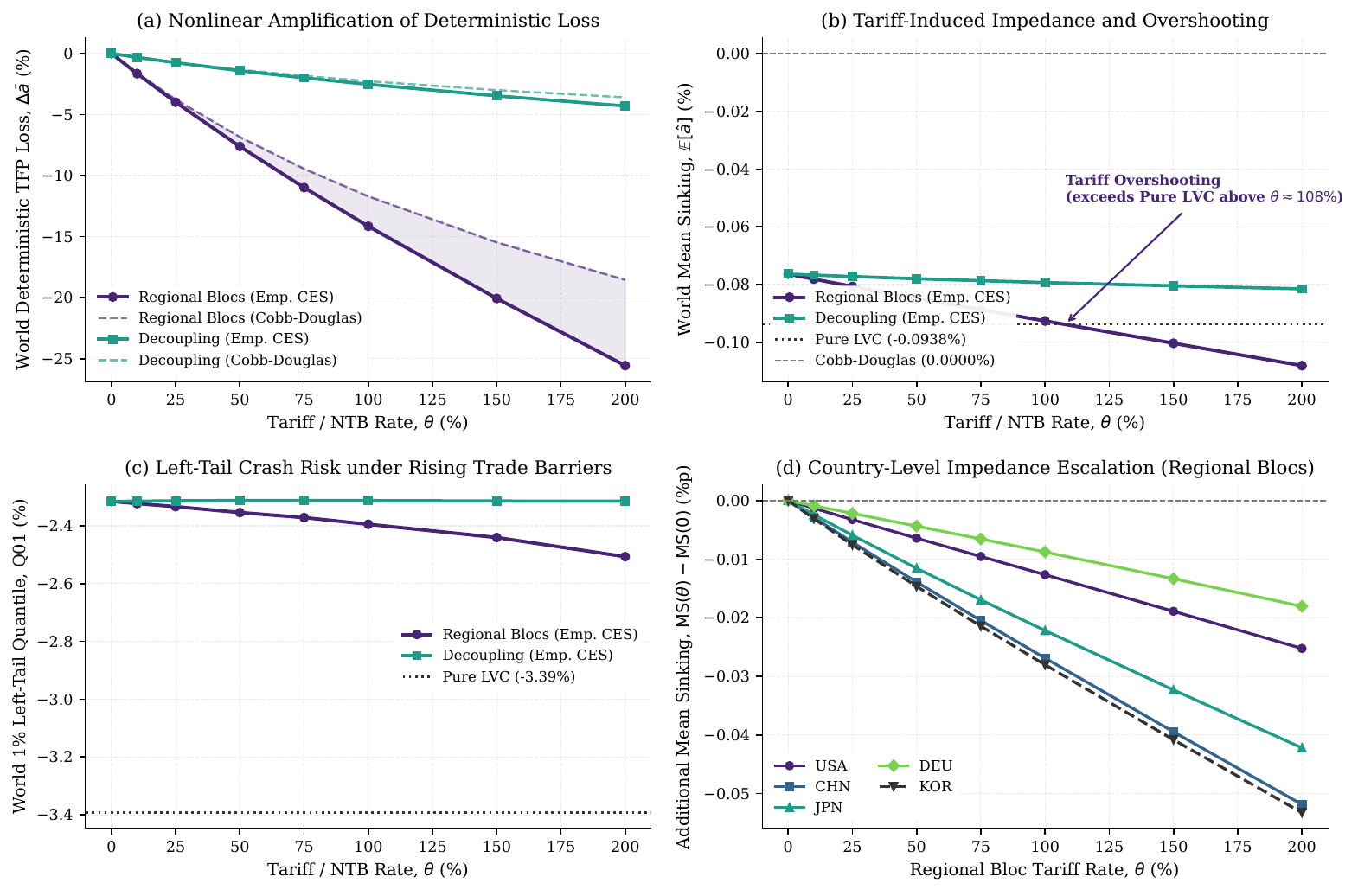}
  \caption{Continuous Tariff Escalation ($\theta \in [0\%, 200\%]$) and Tariff Overshooting. \textit{Notes}: Panel~(a) compares world GDP-weighted deterministic TFP losses under empirical CES technologies against the Cobb--Douglas benchmark, illustrating nonlinear loss amplification up to $+37.8\%$ at $\theta = 200\%$ under Regional Blocs. Panel~(b) tracks world Mean Sinking across rising trade barriers; under Regional Blocs, stochastic impedance deteriorates beyond Pure LVC ($-0.0938\%$) above $\theta \approx 108\%$, reaching $-0.1081\%$ at $\theta = 200\%$ (\emph{tariff overshooting}). Panel~(c) traces the $1\%$ left-tail quantile ($\mathrm{Q01}$), and Panel~(d) plots country-level incremental Mean Sinking under Regional Blocs for five major economies.}
  \label{fig:tariff_sweep}
\end{figure}

Extending the tariff barrier continuously from $\theta = 0\%$ to $\theta = 200\%$ uncovers a striking non-monotonicity between trade fragmentation and autarky, illustrated in Figure~\ref{fig:tariff_sweep}(b)--(d).

\paragraph{1. Tariff Overshooting beyond Pure LVC}
Intuitively, one might expect that raising tariffs indefinitely should gradually move a global value chain toward the domestic autarky benchmark (\texttt{Pure\_LVC}, where world $\mathrm{MS} = -0.0938\%$). Figure~\ref{fig:tariff_sweep}(b) demonstrates that under short-to-medium-run complementarity, the exact opposite occurs once barriers become punitive. Under \texttt{Regional Blocs}, world Mean Sinking deteriorates steadily from $-0.0764\%$ ($\theta = 0\%$) to $-0.0847\%$ ($\theta = 50\%$) and $-0.0926\%$ ($\theta = 100\%$), \emph{crosses below the \texttt{Pure\_LVC} threshold above $\theta \approx 108\%$}, and reaches $-0.1003\%$ at $\theta = 150\%$ and $-0.1081\%$ at $\theta = 200\%$---a stochastic impedance level $15.2\%$ worse than complete domestic localization.

The theoretical reason for this \emph{tariff overshooting} lies in the distinction between technological localization and punitive taxation under complementarity. If Armington elasticities exceeded unity ($\epsilon_i, \eta_i > 1$), prohibitive tariffs would drive equilibrium import shares $1 - \tilde{\omega}_{ijk}(\theta) \propto (1 + \theta)^{1 - \epsilon_i} \to 0$, smoothly eliminating cross-border seams and converging to \texttt{Pure\_LVC}. When $\sigma_{jk}, \epsilon_i, \eta_i < 1$, however, high tariffs do not extinguish indispensable foreign inputs in the short-to-medium run; instead, they trigger a Baumol-type bottleneck trap in which nominal expenditure shares on tariffed inputs expand with $\theta$. A heavily tariffed fragmented economy therefore suffers a worst-of-both-worlds configuration: it retains the full complementary seam drag of Tiers~2 and~3 (unlike \texttt{Pure\_LVC}, where domestic capacity has fully replaced foreign varieties) while simultaneously accumulating severe Tier~1 endogenous share swelling.

\paragraph{2. Asymmetric Volatility and Left-Tail Exposure across Fragmentation Regimes}
Panels~(c) and~(d) of Figure~\ref{fig:tariff_sweep} highlight a sharp divergence between \texttt{Decoupling} and \texttt{Regional Blocs} in tail risk and cross-country incidence:
\begin{itemize}
  \item Under \texttt{Decoupling}, world volatility ($\mathrm{SD} = 0.943\%$ at $\theta = 0\%$ vs.\ $0.942\%$ at $\theta = 200\%$) and the $1\%$ left-tail crash ($\mathrm{Q01} = -2.315\%$ vs.\ $-2.315\%$) remain virtually unchanged even under $200\%$ bilateral tariffs, while Mean Sinking edges down modestly from $-0.0764\%$ to $-0.0815\%$. Because Western economies retain open risk-pooling networks with one another and with non-aligned suppliers, bilateral decoupling inflicts substantial deterministic level losses ($-4.30\%$ at $\theta = 200\%$) without dismantling global variance diversification.
  \item Under \texttt{Regional Blocs}, by contrast, severing inter-regional supply chains simultaneously erodes risk pooling and amplifies network curvature: as $\theta$ rises from $0\%$ to $200\%$, world volatility climbs from $0.943\%$ to $1.015\%$, and the $1\%$ left-tail crash deepens by $0.19$ percentage points from $-2.315\%$ to $-2.507\%$ (though still remaining substantially safer than \texttt{Pure\_LVC}'s $-3.393\%$ because intra-bloc trade preserves regional risk pooling).
  \item At the country level (Figure~\ref{fig:tariff_sweep}(d)), incremental impedance under \texttt{Regional Blocs} escalates most sharply in trade-open, complementary manufacturing hubs in Asia (Korea, China, and Japan) and more gradually in large, relatively self-contained or intra-bloc-integrated economies (the United States and Germany), mirroring the cross-country variation in endogenous Tier~1 share swelling.
\end{itemize}

Taken together, our fragmentation counterfactuals carry a sharp policy lesson: attempting to force supply-chain resilience through punitive tariffs in the short-to-medium run---before domestic substitution technologies are built to raise $\sigma_{jk}$ and $\epsilon_i$---does not merely impose large, nonlinearly accelerating deterministic output losses. It actively degrades stochastic macroeconomic resilience, trapping the fragmented world economy in an endogenous impedance regime strictly worse in expectation than complete localization.
\section{Sensitivity Analysis: Country--Product Heterogeneity in Tier 2}
\label{sec:sensitivity}

As highlighted in Section~\ref{sec:data_resolution}, structural identification of the Upper-Armington elasticity $\epsilon$ faces a fundamental econometric trade-off in multi-country input--output panels. Pooling bilateral flows across the $43$ countries allows credible exchange-rate instrumental variables to eliminate simultaneity bias and identify industry-specific elasticities $(\hat{\eta}_i, \hat{\epsilon}_i)$ simultaneously, but it constrains the domestic-versus-import substitution elasticity $\epsilon_i$ to be common across importing countries $k$. Yet domestic varieties may carry distinct country-specific characters---for example, tightly integrated domestic supplier networks in Japan or Germany versus more standardized domestic intermediates in large, diversified markets---implying country-by-product heterogeneity $\epsilon_{ik}$. In this section, we evaluate both the aggregation sensitivity of our simultaneous 2SLS baseline (comparing the $50$-industry specification against the $2$-group Goods/Services specification) and the robustness of all macroeconomic findings when Tier~2 cross-country homogeneity is fully relaxed.

\subsection{Country-by-Product Sato--Vartia First-Difference NLS (\texttt{SV\_Loc})}
\label{sec:sv_loc_method}

Because the domestic-versus-import margin for a single country--product cell $(i, k)$ varies only over the $T - 1 = 14$ annual transitions, cell-by-cell IV estimation lacks sufficient degrees of freedom. To extract country-specific domestic-good characters $\hat{\epsilon}_{ik}$ without imposing cross-country equality, we exploit the exact two-input Sato--Vartia \citep{sato1976ideal, vartia1976ideal} logarithmic price index property of CES aggregators.

For any continuously active country--product cell $(i, k)$ with interior domestic expenditure shares $s_{ik0,t}, s_{ik0,t-1} \in (0.01, 0.99)$ and positive domestic and import flows ($D_{ik,t}, M_{ik,t} > 1$ million USD), let $\Delta \ln p_{ik,t}$ and $\Delta \ln b_{ik,t}$ denote annual log changes in local-currency domestic and imported composite prices. Under an exact CES Tier~2 aggregator with elasticity $\epsilon_{ik}$, the exact composite price change satisfies the Sato--Vartia identity
\begin{equation}
  y_{ik,t}^{\mathrm{SV}}
  \equiv q_{ik,t}^{\mathrm{SV}}\, \Delta \ln p_{ik,t} + \bigl(1 - q_{ik,t}^{\mathrm{SV}}\bigr)\, \Delta \ln b_{ik,t},
  \qquad
  q_{ik,t}^{\mathrm{SV}} \equiv \frac{L(s_{ik0,t},\, s_{ik0,t-1})}{L(s_{ik0,t},\, s_{ik0,t-1}) + L(1 - s_{ik0,t},\, 1 - s_{ik0,t-1})},
  \label{eq:sv_target}
\end{equation}
where $L(u, v) \equiv (u - v)/(\ln u - \ln v)$ for $u \neq v$ (and $L(u, u) = u$) is the logarithmic mean. Matching $y_{ik,t}^{\mathrm{SV}}$ directly against the implied two-input log-CES price change anchored at lagged domestic shares $s_{ik0,t-1}$ yields the cell-specific first-difference nonlinear least squares (FD-NLS) estimator:
\begin{equation}
  \hat{\epsilon}_{ik}^{\mathrm{SV}}
  = \arg\min_{\epsilon \in [-10,\, 15]} \sum_{t \in \mathcal{T}_{ik}}
  \left[ y_{ik,t}^{\mathrm{SV}}
  - \frac{1}{1 - \epsilon} \ln\!\Bigl( s_{ik0,t-1}\, e^{(1-\epsilon)\Delta \ln p_{ik,t}}
  + (1 - s_{ik0,t-1})\, e^{(1-\epsilon)\Delta \ln b_{ik,t}} \Bigr) \right]^2,
  \label{eq:sv_fdnls}
\end{equation}
estimated across all cells with at least $8$ valid annual transitions and non-trivial relative price variation ($\operatorname{sd}(\Delta \ln p_{ik,t} - \Delta \ln b_{ik,t}) > 10^{-4}$).

Across the $43 \times 56$ panel, $1{,}967$ country--product cells meet these sample criteria, of which $1{,}949$ ($99.1\%$) converge to well-behaved interior optima (only $18$ cells reach the search boundary and fall back, together with missing cells and ROW, to the corresponding Goods or Services median: $0.557$ for goods and $0.735$ for services). Remarkably, even without instrumental variables, Panel~B of Table~\ref{tab:sensitivity} shows that \texttt{SV\_Loc} uncovers sharp, economically intuitive national characters in goods trade ($\operatorname{med} \hat{\epsilon}_{ik}^{\mathrm{SV}}$):
\begin{itemize}
  \item \textbf{Intense domestic complementarity:} Japan ($\operatorname{med} \hat{\epsilon}_{i,\mathrm{JPN}}^{\mathrm{SV}} = -0.008$), Germany ($+0.070$), and France ($+0.158$) exhibit near-Leontief complementarity between domestic and imported goods, consistent with highly specialized domestic supply chains and tightly matched intermediate specifications.
  \item \textbf{Moderate-to-high domestic substitutability:} By contrast, the United States ($+0.480$), Mexico ($+0.667$), China ($+0.728$), Taiwan ($+0.955$), and India ($+1.012$) display substantially higher domestic--import substitutability, with Korea ($+0.335$) and the United Kingdom ($+0.359$) occupying the middle range.
\end{itemize}

\subsection{Robustness of Macroeconomic Impedance, Tail Shielding, and Fragmentation Costs}
\label{sec:sens_results}

To isolate the pure effect of Tier~2 parameterization, we hold Tier~1 ($\hat{\sigma}_{jk}$), Tier~3 ($\hat{\eta}_i$), the \texttt{Pure\_LVC} benchmark ($\mathrm{MS} = -0.0938\%$), and all $N_{\mathrm{sim}} = 2{,}000$ antithetic shock draws completely identical to our baseline, replacing only the Armington block with (i) the $2$-group simultaneous 2SLS estimates (\texttt{Pooled SimIV}) and (ii) the country-by-product FD-NLS estimates (\texttt{SV\_Loc}). Table~\ref{tab:sensitivity} summarizes the global and major-economy comparisons.

\paragraph{1. Invariance of Global Aggregates and Core Mechanisms}
Panel~A of Table~\ref{tab:sensitivity} establishes that all four primary conclusions of the paper are highly robust across specifications:
\begin{enumerate}
  \item \textbf{Universal left-tail shielding:} Every single economy ($44/44$) continues to achieve strictly smaller $1\%$ left-tail crashes under \texttt{Baseline\_GVC} than under \texttt{Pure\_LVC} across all three Armington specifications.
  \item \textbf{Stability between 50-industry and 2-group simultaneous 2SLS:} Collapsing the $50$ industry-specific $(\hat{\eta}_i, \hat{\epsilon}_i)$ pairs into the two pooled Goods/Services pairs leaves world Baseline Mean Sinking ($-0.0764\%$ vs.\ $-0.0787\%$), Tier~2 drag ($-0.0201\%$ vs.\ $-0.0221\%$), deterministic \texttt{Regional 50\%} loss ($-7.617\%$ vs.\ $-7.568\%$), and tariff-induced incremental Mean Sinking ($-0.0084\%\text{p}$ vs.\ $-0.0083\%\text{p}$) virtually unchanged, with $16/44$ versus $17/44$ Pooling-Dominant economies.
  \item \textbf{Persistence of Tier~2 seam dominance under \texttt{SV\_Loc}:} Because \texttt{SV\_Loc} yields a higher cross-country median elasticity for goods ($0.557$) than the IV baseline ($0.158$), world Tier~2 drag moderates from $-0.0201\%$ to $-0.0134\%$, lifting world Baseline Mean Sinking slightly from $-0.0764\%$ to $-0.0695\%$ and raising the net GVC gain $\Delta\mathrm{MS}$ from $+0.0174\%\text{p}$ to $+0.0243\%\text{p}$. Even so, Tier~2 drag remains nearly twice as large as Tier~3 drag ($-0.0074\%$), preserving the dominance of the domestic--import seam.
  \item \textbf{Near-invariance of trade fragmentation costs:} Under \texttt{Regional Blocs} at $\theta = 50\%$, both the deterministic TFP loss ($-7.440\%$ under \texttt{SV\_Loc} vs.\ $-7.617\%$ under Main) and the incremental stochastic Mean Sinking ($\Delta\mathrm{MS}^{\mathrm{Reg50}} = -0.0081\%\text{p}$ vs.\ $-0.0084\%\text{p}$) remain almost identical. This insensitivity reinforces our key finding from Section~\ref{sec:endo_swelling}: because two-thirds of tariff-induced impedance operates through endogenous cost-share swelling inside Tier~1, the stochastic cost of fragmentation does not depend on imposing homogeneous Tier~2 elasticities.
\end{enumerate}

\paragraph{2. Cross-Country Consistency and Informative National Refinements}
Across all $44$ economies, the net GVC--LVC Mean Sinking gain $\Delta\mathrm{MS}_k$ exhibits a Spearman rank correlation of $\rho = +0.9440$ between the Main simultaneous-IV specification and \texttt{SV\_Loc}, with $40$ of $44$ economies ($90.9\%$) retaining the exact same regime classification (Pooling-Dominant increases modestly from $17/44$ to $19/44$).

Panel~B of Table~\ref{tab:sensitivity} demonstrates that the few localized shifts under \texttt{SV\_Loc} align directly with each country's estimated domestic-good character. Among the ten major economies, nine retain their baseline classification---Japan, China, the United Kingdom, Mexico, and Taiwan remain Pooling-Dominant ($\text{P}\!\to\!\text{P}$), while Germany, Korea, France, and India remain Seam-Dominant ($\text{S}\!\to\!\text{S}$). In economies with strong domestic complementarity, the quantitative estimates barely move: Germany's Tier~2 drag is $-0.0097\%$ versus $-0.0100\%$ in Main ($\Delta\mathrm{MS} = -0.0176\%\text{p}$ vs.\ $-0.0179\%\text{p}$), and Japan's net gain is $+0.1398\%\text{p}$ versus $+0.1365\%\text{p}$. The single major-economy regime shift occurs in the United States ($\text{S}\!\to\!\text{P}$): recognizing higher U.S.\ domestic--import substitutability ($\operatorname{med} \hat{\epsilon}_{i,\mathrm{USA}}^{\mathrm{SV}} = +0.480$) shrinks U.S.\ Tier~2 seam drag from $-0.0161\%$ to $-0.0040\%$, tipping its net Mean Sinking gain from slightly negative ($-0.0060\%\text{p}$) to slightly positive ($+0.0062\%\text{p}$)---while Korea similarly moves from $-0.0134\%\text{p}$ to virtually zero ($-0.0007\%\text{p}$). Thus, relaxing Tier~2 homogeneity strengthens rather than weakens the case for GVC integration in large, flexible economies while leaving the global architecture of tail shielding, Tier~2 seam dominance, and tariff-induced impedance intact.
\section{Conclusion}
\label{sec:conclusion}

This paper has investigated how global value chains and trade fragmentation shape both the deterministic level and the stochastic resilience of aggregate productivity in a nonlinear multi-country production network. By embedding a globally exact three-tier nested Armington--CES price system within a unified, internally estimated structural IV framework across $44$ economies and $56$ industries, we have moved beyond log-linear trade models and externally stitched long-run elasticity calibrations to isolate the short-to-medium-run mechanics of endogenous GVC reconfiguration.

Our analysis yields three overarching conclusions. First, empirically, short-to-medium-run global production networks are characterized by pervasive gross complementarity across all three tiers---especially inside domestic production ($\hat{\sigma} \approx 0.50$) and across the domestic-versus-import seam in goods trade ($\hat{\epsilon} = 0.158$ vs.\ $\hat{\eta} = 0.879$, formally rejecting single-tier Armington)---combined with pronounced national complementarity characters. Second, international production sharing delivers a universal macroeconomic insurance benefit: across all $44$ economies, open GVCs substantially compress aggregate productivity volatility and shield against $1\%$ left-tail contractions compared to primarity-preserving domestic localization. In expected productivity, however, economies bifurcate according to the balance between Tier~1 international risk pooling and Tier~2 cross-border seam drag---a classification that remains highly stable ($\rho = +0.944$) even when Tier~2 cross-country homogeneity is fully relaxed. Third, trade fragmentation via escalating tariffs inflicts a double jeopardy driven by endogenous expenditure-share reconfiguration. Because complementary technologies cannot quickly substitute away from tariff-exposed inputs, rising trade barriers both amplify deterministic productivity losses nonlinearly (by up to $+37.8\%$ relative to Cobb--Douglas) and swell import-intensive intermediate cost shares inside Tier~1, generating two-thirds of incremental stochastic impedance. When regional bloc tariffs exceed roughly $108\%$, this compounding of Tier~1 share swelling and persistent Armington seam drag produces \emph{tariff overshooting}, leaving the fragmented world economy with worse stochastic Mean Sinking than complete domestic localization.

These findings carry direct implications for contemporary supply-chain and trade policy. Treating blunt border tariffs or rapid geoeconomic fragmentation as instruments of macroeconomic resilience is counterproductive over the three-year horizon relevant to policy transitions. Punitive tariffs forfeit the risk-pooling insurance of open GVCs without delivering the technological self-sufficiency of a localized economy, trapping firms in an intermediate regime characterized by high deterministic costs and heightened nonlinear vulnerability to sectoral shocks. Genuine supply-chain resilience instead requires policies that directly raise structural elasticities of substitution ($\sigma_{jk}$ and $\epsilon_i$) at critical production bottlenecks---such as harmonizing technical standards across partners, fostering multi-source supplier ecosystems, maintaining targeted strategic buffers, and investing in modular domestic backup capacity---rather than raising tariffs that swell cost shares on complementary foreign inputs.

Several extensions warrant future research. Our framework intentionally abstracts from intertemporal capital accumulation, strategic inventory holding, and endogenous entry and exit of supplier relationships in order to establish exact global uniqueness and transparent tier decompositions. Integrating our three-tier endogenous impedance mechanism into a dynamic general equilibrium model---where sustained tariffs gradually induce fixed-cost investments that raise long-run substitution elasticities $\sigma_{jk}$ and $\epsilon_i$, while transition dynamics expose households to welfare costs from elevated left-tail risk and Mean Sinking---represents a natural next step. Likewise, extending the shock structure beyond independent sectoral TFP innovations to incorporate correlated global demand or geopolitical supply-disruption shocks would further illuminate how nonlinear value chain reconfiguration operates during systemic crises.

\clearpage

\clearpage
\begin{table}[htbp]
\centering
\begin{threeparttable}
\caption{Tier 1 Producer CES Elasticity Estimates ($\hat{\sigma}_{jk}$): Horizon Comparison and National Structural Characters}
\label{tab:tier1_estimates}
\scriptsize
\begin{tabular}{l S[table-format=1.3] c S[table-format=3.1] c S[table-format=2.1] S[table-format=1.3] c S[table-format=2.1]}
\toprule
\multicolumn{9}{l}{\textit{Panel A: Horizon Comparison ($h$-Year Overlapping Differences, Output-Weighted Leave-One-Out IV)}} \\
\midrule
{Horizon} & {Pooled $\hat{\sigma}$} & {(SE)} & {$F_{\text{cl}}$} & {Valid $(j,k)$} & {GO Cov.\ (\%)} & {Median $\hat{\sigma}_{jk}$} & {IQR} & {$\hat{\sigma}_{jk}<1$ (\%)} \\
\midrule
$h=1$ & 0.376 & (0.062) & 321.5 & 1717/2270 & 66.8 & 0.422 & [0.051, 0.775] & 86.0 \\
$h=2$ & 0.442 & (0.046) & 463.8 & 1744/2270 & 69.9 & 0.469 & [0.114, 0.795] & 84.7 \\
\textbf{$h=3$ (Main)} & 0.498 & (0.046) & 538.6 & 1697/2270 & 71.3 & 0.500 & [0.144, 0.863] & 81.1 \\
$h=5$ & 0.546 & (0.049) & 579.7 & 1642/2270 & 67.6 & 0.534 & [0.158, 0.919] & 78.3 \\
\midrule
\multicolumn{9}{l}{\textit{Panel B: Country-Level Pooled Complementarity Character ($\hat{\sigma}_k$, Selected Economies, Sorted by $h=3$)}} \\
\midrule
{Country} & {$h=1$} & {$F_{h=1}$} & {$h=2$} & {$F_{h=2}$} & {\textbf{$h=3$}} & {$F_{h=3}$} & {$h=5$} & {$F_{h=5}$} \\
\midrule
JPN & -1.93 & 1.7 & -0.12 & 26.1 & +0.15 & 39.0 & +0.31 & 45.4 \\
USA & +0.05 & 52.8 & +0.13 & 45.1 & +0.16 & 42.8 & +0.20 & 44.6 \\
CHE & -0.15 & 22.0 & +0.03 & 16.9 & +0.18 & 13.8 & +0.30 & 12.2 \\
FRA & +0.17 & 223.7 & +0.19 & 205.9 & +0.22 & 244.4 & +0.27 & 286.9 \\
ITA & +0.19 & 82.4 & +0.20 & 138.8 & +0.22 & 168.6 & +0.25 & 163.1 \\
AUS & -0.07 & 4.7 & +0.11 & 6.2 & +0.23 & 6.0 & +0.38 & 6.1 \\
GBR & +0.56 & 25.2 & +0.38 & 32.6 & +0.32 & 30.4 & +0.44 & 24.5 \\
DEU & +0.14 & 129.1 & +0.24 & 160.9 & +0.33 & 178.7 & +0.38 & 170.6 \\
MEX & +0.10 & 242.1 & +0.22 & 240.6 & +0.38 & 135.7 & +0.39 & 189.7 \\
CHN & +0.28 & 39.2 & +0.35 & 26.6 & +0.41 & 36.3 & +0.45 & 38.0 \\
BRA & +0.42 & 14.9 & +0.43 & 17.9 & +0.53 & 16.9 & +0.55 & 13.4 \\
IND & +0.53 & 41.6 & +0.50 & 31.5 & +0.55 & 26.2 & +0.55 & 19.5 \\
KOR & +0.11 & 335.0 & +0.44 & 231.6 & +0.59 & 194.2 & +0.68 & 239.7 \\
NLD & +0.74 & 106.7 & +1.10 & 71.9 & +0.97 & 50.8 & +0.88 & 36.3 \\
MLT & +1.06 & 185.0 & +1.02 & 235.2 & +1.14 & 334.4 & +1.26 & 404.9 \\
\bottomrule
\end{tabular}
\begin{tablenotes}[flushleft]
\footnotesize
\item \textit{Notes}: Estimated from WIOD (2000--2014, 43 economies $\times$ 56 industries) via weighted 2SLS with 2010 gross-output-weighted leave-one-out foreign price instruments. Standard errors are clustered by country in pooled regressions and by input $i$ in country-by-industry regressions. Cells with $F_{\text{cl}} < 10$ or $\hat{\pi} \le 0$ fall back hierarchically to industry-pooled $\hat{\sigma}_j$ (54/56 industries pass at $h=3$).
\end{tablenotes}
\end{threeparttable}
\end{table}

\begin{table}[htbp]
\centering
\begin{threeparttable}
\caption{Simultaneous 2SLS Estimation of Nested Armington Elasticities ($\hat{\eta}_i, \hat{\epsilon}_i$) and Nested Structure Tests ($H_0\!: \eta = \epsilon$)}
\label{tab:tier23_simultaneous}
\scriptsize
\begin{tabular}{ll S[table-format=+1.3] c S[table-format=+1.3] c S[table-format=3.1] S[table-format=3.1] S[table-format=+1.2] S[table-format=1.3]}
\toprule
{Sector Group} & {Specification} & {$\hat{\eta}$ (Tier 3)} & {(SE)} & {$\hat{\epsilon}$ (Tier 2)} & {(SE)} & {$\text{SW-}F_1$} & {$\text{SW-}F_2$} & {$t(\eta=\epsilon)$} & {$p$-val.} \\
\midrule
\multicolumn{10}{l}{\textit{Panel A: Horizon Profile under Orthogonal Price Decomposition (SV-$b$, $h = 1, 2, 3, 5$)}} \\
\midrule
Goods & $h=1$ & +0.877 & (0.094) & +0.158 & (0.276) & 195.8 & 85.8 & +2.70 & 0.007 \\
 & $h=2$ & +0.876 & (0.109) & +0.178 & (0.275) & 241.0 & 134.4 & +2.78 & 0.005 \\
 & \textbf{$h=3$ (Main)} & +0.879 & (0.150) & +0.158 & (0.237) & 257.1 & 148.5 & +3.23 & 0.001 \\
 & $h=5$ & +1.003 & (0.264) & +0.319 & (0.291) & 163.7 & 56.8 & +1.93 & 0.054 \\
\addlinespace[2pt]
Manufacturing & $h=1$ & +0.856 & (0.097) & +0.153 & (0.268) & 182.0 & 126.1 & +2.68 & 0.007 \\
 & $h=2$ & +0.849 & (0.115) & +0.228 & (0.264) & 237.6 & 175.2 & +2.42 & 0.015 \\
 & \textbf{$h=3$ (Main)} & +0.851 & (0.155) & +0.225 & (0.234) & 262.0 & 195.2 & +2.63 & 0.009 \\
 & $h=5$ & +0.954 & (0.276) & +0.350 & (0.275) & 167.6 & 92.1 & +1.70 & 0.088 \\
\addlinespace[2pt]
Services & $h=1$ & +0.219 & (0.148) & +0.887 & (0.211) & 190.3 & 255.4 & -2.58 & 0.010 \\
 & $h=2$ & +0.211 & (0.212) & +0.855 & (0.194) & 214.3 & 245.1 & -2.17 & 0.030 \\
 & \textbf{$h=3$ (Main)} & +0.306 & (0.300) & +0.796 & (0.200) & 214.9 & 252.1 & -1.31 & 0.189 \\
 & $h=5$ & +0.351 & (0.385) & +0.756 & (0.290) & 224.6 & 155.6 & -0.85 & 0.394 \\
\addlinespace[2pt]
All 56 Industries & $h=1$ & +0.703 & (0.070) & +0.335 & (0.213) & 274.4 & 136.6 & +1.86 & 0.063 \\
 & $h=2$ & +0.715 & (0.110) & +0.341 & (0.216) & 303.7 & 211.2 & +1.91 & 0.057 \\
 & \textbf{$h=3$ (Main)} & +0.738 & (0.154) & +0.318 & (0.187) & 304.8 & 231.0 & +2.27 & 0.023 \\
 & $h=5$ & +0.843 & (0.248) & +0.436 & (0.233) & 207.9 & 99.2 & +1.38 & 0.167 \\
\midrule
\multicolumn{10}{l}{\textit{Panel B: Index and Estimator Comparison at $h=3$ (SV-$b$ vs.\ T\"{o}rnqvist-$b$ vs.\ Berry Nested Logit)}} \\
\midrule
Goods & Ortho (SV-$b$) & +0.879 & (0.150) & +0.158 & (0.237) & 257.1 & 148.5 & +3.23 & 0.001 \\
 & Ortho (TQ-$b$) & +0.879 & (0.150) & +0.157 & (0.237) & 256.8 & 148.6 & +3.23 & 0.001 \\
 & Berry (no $b$) & +0.875 & (0.171) & +0.232 & (0.321) & 204.8 & 1.0 & -0.88 & 0.378 \\
\addlinespace[2pt]
Services & Ortho (SV-$b$) & +0.306 & (0.300) & +0.796 & (0.200) & 214.9 & 252.1 & -1.31 & 0.189 \\
 & Ortho (TQ-$b$) & +0.306 & (0.300) & +0.796 & (0.200) & 214.7 & 252.4 & -1.31 & 0.189 \\
 & Berry (no $b$) & +0.282 & (0.273) & +0.779 & (0.184) & 283.4 & 5.7 & +2.02 & 0.043 \\
\addlinespace[2pt]
All 56 Industries & Ortho (SV-$b$) & +0.738 & (0.154) & +0.318 & (0.187) & 304.8 & 231.0 & +2.27 & 0.023 \\
 & Ortho (TQ-$b$) & +0.738 & (0.154) & +0.317 & (0.187) & 304.4 & 230.5 & +2.27 & 0.023 \\
 & Berry (no $b$) & +0.738 & (0.167) & +0.343 & (0.204) & 285.9 & 3.6 & -1.21 & 0.226 \\
\bottomrule
\end{tabular}
\begin{tablenotes}[flushleft]
\footnotesize
\item \textit{Notes}: Three-way fixed effects (importer trend, exporter trend, and year FE) absorbed within each industry; two-way clustered standard errors (importer $k \times$ exporter $\ell$). $\text{SW-}F_1$ and $\text{SW-}F_2$ denote \citet{sanderson2016weak} conditional first-stage $F$-statistics. In the Berry specification, $\text{SW-}F_2$ instruments the conditional import share $\Delta_h \ln \tilde{s}_{ik\ell,t}$, which loses first-stage power whenever $\eta \approx 1$. At $h=3$ under Ortho (SV-$b$), 50 of 56 individual industries pass both $\text{SW-}F \ge 10$ ($N=392{,}180$ total observations, excluding China's WTO-accession trend). Including China yields Goods $\hat{\eta}=0.875$, $\hat{\epsilon}=0.116$ ($t=+4.11, p<0.001$).
\end{tablenotes}
\end{threeparttable}
\end{table}

\begin{table}[htbp]
\centering
\begin{threeparttable}
\caption{Exact Tier Decomposition of Stochastic Mean Sinking ($\mathbb{E}[\tilde{a}_k]$), Tail Shielding, and Regional Tariff Escalation (Main Specification)}
\label{tab:tier_decomp}
\scriptsize
\begin{tabular}{l S[table-format=-1.4] S[table-format=-1.4] S[table-format=+1.4] S[table-format=+1.4] S[table-format=-1.4] S[table-format=-1.4] S[table-format=+1.4] S[table-format=+1.3] S[table-format=-1.4]}
\toprule
{Economy} & {$\text{MS}^{\text{GVC}}$} & {$\text{MS}^{\text{LVC}}$} & {$\Delta\text{MS}$} & {Pool (T1)} & {Drag (T2)} & {Drag (T3)} & {Inter.} & {Q01 Shield} & {$\Delta\text{MS}^{\text{Reg50}}$} \\
\midrule
\textbf{World (GDP-wgt.)} & -0.0764 & -0.0938 & +0.0174 & +0.0453 & -0.0201 & -0.0074 & -0.0003 & +1.077 & -0.0084 \\
\midrule
USA & -0.0484 & -0.0424 & -0.0060 & +0.0148 & -0.0161 & -0.0046 & -0.0002 & +0.670 & -0.0064 \\
CHN & -0.1158 & -0.1319 & +0.0161 & +0.0536 & -0.0314 & -0.0055 & -0.0005 & +1.480 & -0.0139 \\
JPN & -0.0677 & -0.2042 & +0.1365 & +0.1566 & -0.0163 & -0.0035 & -0.0003 & +2.326 & -0.0116 \\
DEU & -0.0430 & -0.0251 & -0.0179 & +0.0018 & -0.0100 & -0.0096 & -0.0001 & +0.428 & -0.0044 \\
KOR & -0.0853 & -0.0719 & -0.0134 & +0.0199 & -0.0264 & -0.0067 & -0.0002 & +1.123 & -0.0146 \\
GBR & -0.1308 & -0.2100 & +0.0792 & +0.1262 & -0.0379 & -0.0094 & +0.0002 & +1.325 & -0.0054 \\
FRA & -0.0392 & -0.0248 & -0.0144 & +0.0014 & -0.0083 & -0.0075 & -0.0001 & +0.252 & -0.0050 \\
IND & -0.0530 & -0.0318 & -0.0212 & -0.0016 & -0.0155 & -0.0040 & -0.0001 & +0.353 & -0.0096 \\
MEX & -0.1826 & -0.2827 & +0.1001 & +0.1656 & -0.0587 & -0.0036 & -0.0032 & +2.450 & -0.0064 \\
TWN & -0.2420 & -0.8970 & +0.6550 & +0.7608 & -0.0969 & -0.0065 & -0.0024 & +8.395 & -0.0160 \\
\bottomrule
\end{tabular}
\begin{tablenotes}[flushleft]
\footnotesize
\item \textit{Notes}: Units are percentages (\%) for levels and percentage points (\%p) for differences, computed via antithetic Monte Carlo ($N_{\text{sim}}=2{,}000$; Cobb--Douglas $\text{MS} \equiv 0.0000\%$). Exact identity: $\Delta\text{MS} \equiv \text{MS}^{\text{GVC}} - \text{MS}^{\text{LVC}} = \text{Pool (T1)} + \text{Drag (T2)} + \text{Drag (T3)} + \text{Inter.}$, where $\Delta\text{MS} \ge 0$ defines \textit{Pooling-Dominant} economies and $\Delta\text{MS} < 0$ defines \textit{Seam-Dominant} economies. Q01 Shield $= \text{Q01}^{\text{GVC}} - \text{Q01}^{\text{LVC}} > 0$ for all 44 economies. $\Delta\text{MS}^{\text{Reg50}} = \text{MS}^{\text{Reg50}} - \text{MS}^{\text{GVC}}$ at $\theta = 50\%$.
\end{tablenotes}
\end{threeparttable}
\end{table}

\begin{table}[htbp]
\centering
\begin{threeparttable}
\caption{Cross-Sectional Structural Determinants of Pooling-Dominant vs.\ Seam-Dominant Regimes (43 Economies)}
\label{tab:cross_section}
\scriptsize
\begin{tabular}{l S[table-format=2.3] S[table-format=2.3] S[table-format=+1.3] S[table-format=+1.3] S[table-format=+1.3]}
\toprule
{Structural Indicator} & {Pooling-Dom.\ Med.} & {Seam-Dom.\ Med.} & {$\rho(\Delta\text{MS})$} & {$\rho(\text{Pool T1})$} & {$\rho(\text{Arm.\ Drag})$} \\
\midrule
Autarkic Volatility ($\text{SD}^{\text{LVC}}$, \%) & 2.167 & 1.011 & +0.428 & +0.699 & -0.857 \\
GO-Weighted Micro Volatility ($\hat{\tau}_{jk}$, \%) & 4.800 & 2.358 & +0.407 & +0.636 & -0.788 \\
Imported Intermediate Input Share (\%) & 27.211 & 22.198 & -0.122 & +0.001 & -0.308 \\
Tier 1 Complementarity ($1 - \hat{\sigma}_{jk}$, GO-wgt.) & 0.436 & 0.375 & +0.277 & +0.140 & +0.159 \\
Primary Factor Share ($\alpha_{jk}$, GO-wgt., \%) & 49.302 & 49.192 & +0.173 & +0.033 & +0.342 \\
Import Source Concentration (HHI) & 0.209 & 0.210 & +0.097 & +0.224 & -0.299 \\
\bottomrule
\end{tabular}
\begin{tablenotes}[flushleft]
\footnotesize
\item \textit{Notes}: Spearman rank correlations across 43 individual WIOD economies (excluding ROW). Across all 44 economies, 17 are Pooling-Dominant (32.2\% of world GDP) and 27 are Seam-Dominant (67.8\% of world GDP), while all 44/44 achieve lower volatility and smaller 1\% left-tail crashes under GVC. Since $\text{Arm.\ Drag} = \text{Drag (T2)} + \text{Drag (T3)} < 0$, negative correlations indicate larger absolute seam drag.
\end{tablenotes}
\end{threeparttable}
\end{table}

\begin{table}[htbp]
\centering
\begin{threeparttable}
\caption{Sensitivity Analysis: Simultaneous 2SLS (50-Industry and 2-Group) vs.\ Country-by-Product Tier 2 Sato--Vartia FD-NLS (\texttt{SV\_Loc})}
\label{tab:sensitivity}
\scriptsize
\begin{tabular}{l S[table-format=-1.4] S[table-format=-1.4] S[table-format=-1.4] S[table-format=+1.4] S[table-format=-1.3] S[table-format=-1.4] c c}
\toprule
\multicolumn{9}{l}{\textit{Panel A: World GDP-Weighted Averages and Global Classification Robustness}} \\
\midrule
{Armington Specification} & {Base MS} & {Drag (T2)} & {Drag (T3)} & {$\Delta\text{MS}$} & {Reg50 Det} & {$\Delta\text{MS}^{\text{Reg50}}$} & {Pool-Dom.} & {Q01 Shield} \\
\midrule
Main: SimIV 50-Ind. & -0.0764 & -0.0201 & -0.0074 & +0.0174 & -7.617 & -0.0084 & 17/44 & 44/44 \\
Pooled SimIV (2-Grp) & -0.0787 & -0.0221 & -0.0078 & +0.0151 & -7.568 & -0.0083 & 16/44 & 44/44 \\
Sens.: Tier 2 SV\_Loc & -0.0695 & -0.0134 & -0.0074 & +0.0243 & -7.440 & -0.0081 & 19/44 & 44/44 \\
\midrule
\multicolumn{9}{l}{\textit{Panel B: Major Economies --- Domestic-Good Character ($\operatorname{med}\,\hat{\epsilon}_{ik}^{\text{SV\_Loc}}$, Goods) and Regime Comparison}} \\
\midrule
{Economy} & {$\operatorname{med}\,\hat{\epsilon}_{ik}^{\text{SV}}$} & {$\text{T2}^{\text{Main}}$} & {$\text{T2}^{\text{SV}}$} & {$\Delta\text{MS}^{\text{Main}}$} & {$\Delta\text{MS}^{\text{SV}}$} & {$\Delta\text{MS}^{\text{Reg50}}_{\text{SV}}$} & {Regime Shift} & {Q01 Shield$_{\text{SV}}$} \\
\midrule
USA & +0.480 & -0.0161 & -0.0040 & -0.0060 & +0.0062 & -0.0049 & S$\to$P & +0.69 \\
CHN & +0.728 & -0.0314 & -0.0265 & +0.0161 & +0.0212 & -0.0148 & P$\to$P & +1.48 \\
JPN & -0.008 & -0.0163 & -0.0131 & +0.1365 & +0.1398 & -0.0117 & P$\to$P & +2.33 \\
DEU & +0.070 & -0.0100 & -0.0097 & -0.0179 & -0.0176 & -0.0043 & S$\to$S & +0.42 \\
KOR & +0.335 & -0.0264 & -0.0138 & -0.0134 & -0.0007 & -0.0142 & S$\to$S & +1.15 \\
GBR & +0.359 & -0.0379 & -0.0567 & +0.0792 & +0.0596 & -0.0011 & P$\to$P & +1.32 \\
FRA & +0.158 & -0.0083 & -0.0058 & -0.0144 & -0.0119 & -0.0051 & S$\to$S & +0.25 \\
IND & +1.012 & -0.0155 & -0.0031 & -0.0212 & -0.0088 & -0.0117 & S$\to$S & +0.38 \\
MEX & +0.667 & -0.0587 & -0.0160 & +0.1001 & +0.1455 & -0.0087 & P$\to$P & +2.59 \\
TWN & +0.955 & -0.0969 & -0.0151 & +0.6550 & +0.7386 & -0.0178 & P$\to$P & +8.46 \\
\bottomrule
\end{tabular}
\begin{tablenotes}[flushleft]
\footnotesize
\item \textit{Notes}: Tier 1 ($\hat{\sigma}_{jk}$), Tier 3 ($\hat{\eta}_i$), Pure LVC ($\text{MS}=-0.0938\%$), and antithetic draws are held identical across Main and \texttt{SV\_Loc}. Across all 44 economies, Main vs.\ \texttt{SV\_Loc} yields a Spearman rank correlation of $\rho = +0.9440$ for $\Delta\text{MS}$ and 40/44 (90.9\%) regime classification agreement (P = Pooling-Dominant, S = Seam-Dominant).
\end{tablenotes}
\end{threeparttable}
\end{table}

\clearpage
\appendix
\section{Mathematical Proofs and Analytical Derivations}
\label{app:proofs}

This appendix provides the complete proof of Proposition~\ref{prop:contraction}---including global uniqueness and explicit viability bounds for arbitrary real elasticities---followed by the exact linearity result under Cobb--Douglas technologies and the derivations of equations~\eqref{eq:jensen_ces} and~\eqref{eq:det_envelope}.

\subsection{Proof of Proposition~\ref{prop:contraction} and Explicit Viability Bounds}
\label{app:contraction_proof}

To streamline notation, define the weighted log-CES aggregator $M_\varrho(\mathbf{y}; \mathbf{s})$ for any finite real elasticity $\varrho \in \mathbb{R}$, log-price vector $\mathbf{y} \in \mathbb{R}^m$, and probability weight vector $\mathbf{s} \in \Delta^{m-1}$ ($s_n \ge 0$, $\sum_{n=1}^m s_n = 1$) by
\begin{equation}
  M_\varrho(\mathbf{y}; \mathbf{s}) \equiv
  \begin{cases}
    \dfrac{1}{1 - \varrho} \ln \!\left( \displaystyle\sum_{n=1}^{m} s_n \exp\!\bigl((1 - \varrho) y_n\bigr) \right), & \varrho \neq 1, \\[10pt]
    \displaystyle\sum_{n=1}^{m} s_n y_n, & \varrho = 1.
  \end{cases}
  \label{eq:app_logces}
\end{equation}
We first record four elementary properties of $M_\varrho(\cdot; \mathbf{s})$ that hold for every $\varrho \in \mathbb{R}$ (including $\varrho \le 0$):
\begin{enumerate}
  \item[\textup{(P1)}] \emph{Smoothness and Shephard gradient:} $M_\varrho(\cdot; \mathbf{s}) \in C^\infty(\mathbb{R}^m)$, and its partial derivatives equal the endogenous expenditure shares,
  \begin{equation}
    \frac{\partial M_\varrho(\mathbf{y}; \mathbf{s})}{\partial y_n}
    = \tilde{s}_n(\mathbf{y})
    \equiv \frac{s_n \exp\!\bigl((1 - \varrho) y_n\bigr)}{\sum_{r=1}^{m} s_r \exp\!\bigl((1 - \varrho) y_r\bigr)} \ge 0,
    \qquad \sum_{n=1}^{m} \tilde{s}_n(\mathbf{y}) = 1.
    \label{eq:app_grad}
  \end{equation}
  \item[\textup{(P2)}] \emph{Monotonicity:} $\mathbf{y} \le \mathbf{y}'$ (componentwise) implies $M_\varrho(\mathbf{y}; \mathbf{s}) \le M_\varrho(\mathbf{y}'; \mathbf{s})$.
  \item[\textup{(P3)}] \emph{Translation invariance:} $M_\varrho(\mathbf{y} + c\mathbf{1}; \mathbf{s}) = M_\varrho(\mathbf{y}; \mathbf{s}) + c$ for all $c \in \mathbb{R}$.
  \item[\textup{(P4)}] \emph{Internality:} $\min_{n :\, s_n > 0} y_n \le M_\varrho(\mathbf{y}; \mathbf{s}) \le \max_{n :\, s_n > 0} y_n$.
\end{enumerate}

Let $\mathcal{A} \subseteq \{1, \dots, N\} \times \{1, \dots, R\}$ denote the set of active sector--country pairs (for inactive cells, $x_{jk} \equiv 0$ identically; without loss of generality we restrict the state space to $\mathbb{R}^{|\mathcal{A}|}$, which we continue to denote $\mathbb{R}^{RN}$ for brevity). Using \eqref{eq:app_logces}, the three nested tiers of the fixed-point map $T(\mathbf{x}; \ln \mathbf{z}, \boldsymbol{\theta})$ in \eqref{eq:fixed_point} are written compactly as
\begin{align*}
  \ln b_{ik}(\mathbf{x}) &= M_{\eta_i}\!\bigl(\{ \ln(1 + \theta_{ik\ell}) + x_{i\ell} \}_{\ell \neq k};\, \{\mu_{ik\ell}\}_{\ell \neq k}\bigr), \\
  \ln c_{ijk}(\mathbf{x}) &= M_{\epsilon_i}\!\bigl((x_{ik}, \ln b_{ik}(\mathbf{x}));\, (\omega_{ijk}, 1 - \omega_{ijk})\bigr), \\
  T_{jk}(\mathbf{x}) &= -\ln z_{jk} + M_{\sigma_{jk}}\!\bigl((0, \ln c_{1jk}(\mathbf{x}), \dots, \ln c_{Njk}(\mathbf{x}));\, (\alpha_{jk}, \gamma_{1jk}, \dots, \gamma_{Njk})\bigr).
\end{align*}

\begin{proof}[Proof of Proposition~\ref{prop:contraction}]
By \textup{(P1)} and the chain rule, $T$ is $C^\infty$ on $\mathbb{R}^{RN}$, and every entry of its Jacobian $J_T(\mathbf{x}) = \bigl(\partial T_{jk}(\mathbf{x}) / \partial x_{i\ell}\bigr)$ is nonnegative. Computing the row sum of $J_T(\mathbf{x})$ for any active pair $(j, k)$ yields
\begin{equation}
  \sum_{i=1}^{N} \sum_{\ell=1}^{R} \left| \frac{\partial T_{jk}(\mathbf{x})}{\partial x_{i\ell}} \right|
  = \sum_{i=1}^{N} \tilde{\gamma}_{ijk}(\mathbf{x}) \left[ \tilde{\omega}_{ijk}(\mathbf{x}) + \bigl(1 - \tilde{\omega}_{ijk}(\mathbf{x})\bigr) \sum_{\ell \neq k} \tilde{\mu}_{ik\ell}(\mathbf{x}) \right]
  = \sum_{i=1}^{N} \tilde{\gamma}_{ijk}(\mathbf{x})
  = 1 - \tilde{\alpha}_{jk}(\mathbf{x}),
  \label{eq:app_rowsum}
\end{equation}
where we used $\sum_{\ell \neq k} \tilde{\mu}_{ik\ell}(\mathbf{x}) = 1$ whenever $1 - \omega_{ijk} > 0$, and the identity $\tilde{\alpha}_{jk}(\mathbf{x}) + \sum_{i=1}^N \tilde{\gamma}_{ijk}(\mathbf{x}) = 1$ from \eqref{eq:app_grad}.

Now let $\mathcal{B} = [\underline{x}, \overline{x}]^{RN} \subset \mathbb{R}^{RN}$ be any compact box satisfying $T(\mathcal{B}) \subseteq \mathcal{B}$. Because $\alpha_{jk} > 0$ for every active sector and $\ln c_{ijk}(\mathbf{x})$ is continuous on the compact set $\mathcal{B}$, the endogenous primarity
\begin{equation}
  \tilde{\alpha}_{jk}(\mathbf{x})
  = \frac{\alpha_{jk}}{\alpha_{jk} + \sum_{i=1}^{N} \gamma_{ijk} \exp\!\bigl((1 - \sigma_{jk}) \ln c_{ijk}(\mathbf{x})\bigr)}
  \label{eq:app_primarity}
\end{equation}
is strictly positive and continuous on $\mathcal{B}$. By Weierstrass's extreme value theorem, $\underline{\alpha} \equiv \min_{j,k} \min_{\mathbf{x} \in \mathcal{B}} \tilde{\alpha}_{jk}(\mathbf{x}) > 0$, so $q \equiv 1 - \underline{\alpha} \in [0, 1)$.

Take any $\mathbf{x}, \mathbf{y} \in \mathcal{B}$. Since $\mathcal{B}$ is convex, the line segment $\mathbf{u}(s) \equiv \mathbf{y} + s(\mathbf{x} - \mathbf{y})$ lies in $\mathcal{B}$ for all $s \in [0, 1]$. Applying the fundamental theorem of calculus to each component $T_{jk}$ gives
\begin{align*}
  \bigl| T_{jk}(\mathbf{x}) - T_{jk}(\mathbf{y}) \bigr|
  &= \left| \int_{0}^{1} \nabla T_{jk}\bigl(\mathbf{u}(s)\bigr) \cdot (\mathbf{x} - \mathbf{y})\, ds \right| \\
  &\le \int_{0}^{1} \left( \sum_{i=1}^{N} \sum_{\ell=1}^{R} \left| \frac{\partial T_{jk}(\mathbf{u}(s))}{\partial x_{i\ell}} \right| \right) \|\mathbf{x} - \mathbf{y}\|_\infty \, ds \\
  &= \int_{0}^{1} \bigl(1 - \tilde{\alpha}_{jk}(\mathbf{u}(s))\bigr)\, ds \cdot \|\mathbf{x} - \mathbf{y}\|_\infty
  \le (1 - \underline{\alpha})\, \|\mathbf{x} - \mathbf{y}\|_\infty.
\end{align*}
Taking the maximum over $(j, k)$ yields $\|T(\mathbf{x}) - T(\mathbf{y})\|_\infty \le q \|\mathbf{x} - \mathbf{y}\|_\infty$ for all $\mathbf{x}, \mathbf{y} \in \mathcal{B}$. Since $(\mathcal{B}, \|\cdot\|_\infty)$ is a complete metric space and $T(\mathcal{B}) \subseteq \mathcal{B}$, Banach's fixed-point theorem establishes existence and uniqueness of $\mathbf{x}^* \in \mathcal{B}$ and geometric convergence $\|\mathbf{x}^{(m)} - \mathbf{x}^*\|_\infty \le q^m \|\mathbf{x}^{(0)} - \mathbf{x}^*\|_\infty$ for any $\mathbf{x}^{(0)} \in \mathcal{B}$.
\end{proof}

\begin{corollary}[Unconditional Global Uniqueness on $\mathbb{R}^{RN}$]
\label{cor:global_unique}
For any $(\ln \mathbf{z}, \boldsymbol{\theta})$ and any finite real elasticities $(\sigma_{jk}, \epsilon_i, \eta_i) \in \mathbb{R}$, the fixed-point equation $\mathbf{x} = T(\mathbf{x}; \ln \mathbf{z}, \boldsymbol{\theta})$ admits at most one solution in $\mathbb{R}^{RN}$.
\end{corollary}

\begin{proof}
Suppose $\mathbf{x}^*, \mathbf{y}^* \in \mathbb{R}^{RN}$ both satisfy $T(\mathbf{x}^*) = \mathbf{x}^*$ and $T(\mathbf{y}^*) = \mathbf{y}^*$. The connecting line segment $L = \{ \mathbf{y}^* + s(\mathbf{x}^* - \mathbf{y}^*) : s \in [0, 1] \}$ is compact and convex. Repeating the integral estimate above on $L$ yields $\underline{\alpha}_L \equiv \min_{j,k} \min_{\mathbf{u} \in L} \tilde{\alpha}_{jk}(\mathbf{u}) > 0$ and hence $\|\mathbf{x}^* - \mathbf{y}^*\|_\infty = \|T(\mathbf{x}^*) - T(\mathbf{y}^*)\|_\infty \le (1 - \underline{\alpha}_L) \|\mathbf{x}^* - \mathbf{y}^*\|_\infty$. Thus $\underline{\alpha}_L \|\mathbf{x}^* - \mathbf{y}^*\|_\infty \le 0$, forcing $\mathbf{x}^* = \mathbf{y}^*$.
\end{proof}

\paragraph{Explicit Sufficient Viability Conditions for an Invariant Box $\mathcal{B} = [\underline{x}, \overline{x}]^{RN}$}
Let $u \equiv \max_{j,k} (-\ln z_{jk})$, $l \equiv \min_{j,k} (-\ln z_{jk})$, and $\bar{\theta} \equiv \max_{i,k,\ell} \ln(1 + \theta_{ik\ell}) \ge 0$. For each active sector $(j, k)$, define the scalar upper/lower envelope function $f_{jk}(y) \equiv M_{\sigma_{jk}}\bigl((0, y);\, (\alpha_{jk}, 1 - \alpha_{jk})\bigr)$. If $\mathbf{x} \in [\underline{x}, \overline{x}]^{RN}$, then \textup{(P2)}--\textup{(P4)} applied sequentially to Tiers~3, 2, and~1 imply
\begin{equation*}
  \underline{x} \le \ln b_{ik}(\mathbf{x}) \le \overline{x} + \bar{\theta}, \qquad
  \underline{x} \le \ln c_{ijk}(\mathbf{x}) \le \overline{x} + \bar{\theta}, \qquad
  l + f_{jk}(\underline{x}) \le T_{jk}(\mathbf{x}) \le u + f_{jk}(\overline{x} + \bar{\theta}).
\end{equation*}
Hence $T(\mathcal{B}) \subseteq \mathcal{B}$ holds whenever $\underline{x} \le \overline{x}$ satisfy $u + f_{jk}(\overline{x} + \bar{\theta}) \le \overline{x}$ and $l + f_{jk}(\underline{x}) \ge \underline{x}$ for all $(j, k)$. Observe that $f_{jk}'(y) - 1 = -\tilde{\alpha}_{jk}(y) < 0$ everywhere, so $f_{jk}(y) - y$ is strictly decreasing in $y$. Evaluating its limits as $y \to \pm\infty$ yields exact nonlinear Hawkins--Simon viability thresholds:
\begin{enumerate}
  \item \emph{Upper invariance} ($\exists\,\overline{x} < \infty$): automatically satisfied for all sectors with $\sigma_{jk} \ge 1$ or $\alpha_{jk} = 1$, and satisfied for all complementary sectors ($\sigma_{jk} < 1$, $\alpha_{jk} < 1$) if and only if
  \begin{equation}
    u + \bar{\theta} < \min_{\substack{j,k:\,\sigma_{jk} < 1, \\ \alpha_{jk} < 1}} \frac{-\ln(1 - \alpha_{jk})}{1 - \sigma_{jk}}
    \quad \Longleftrightarrow \quad
    \max_{\sigma_{jk} < 1} \bigl( z_{jk}^{-1} (1 + \bar{\theta}) \bigr)^{1 - \sigma_{jk}} (1 - \alpha_{jk}) < 1.
    \label{eq:app_viab_upper}
  \end{equation}
  \item \emph{Lower invariance} ($\exists\,\underline{x} > -\infty$): automatically satisfied for all sectors with $\sigma_{jk} \le 1$ or $\alpha_{jk} = 1$, and satisfied for all substitute sectors ($\sigma_{jk} > 1$, $\alpha_{jk} < 1$) if and only if
  \begin{equation}
    -l < \min_{\substack{j,k:\,\sigma_{jk} > 1, \\ \alpha_{jk} < 1}} \frac{-\ln(1 - \alpha_{jk})}{\sigma_{jk} - 1}
    \quad \Longleftrightarrow \quad
    \max_{\sigma_{jk} > 1} z_{jk}^{\,\sigma_{jk} - 1} (1 - \alpha_{jk}) < 1.
    \label{eq:app_viab_lower}
  \end{equation}
\end{enumerate}
Because $f_{jk}(y) - y$ is strictly decreasing, once \eqref{eq:app_viab_upper} and \eqref{eq:app_viab_lower} hold, one can always choose $\underline{x} \le \overline{x}$ to form a nonempty invariant box $\mathcal{B}$, with explicit contraction bound $\underline{\alpha} \ge \min_{j,k} \alpha_{jk} \bigl[\alpha_{jk} + (1 - \alpha_{jk}) \exp\bigl(\max\{(1-\sigma_{jk})(\overline{x}+\bar{\theta}),\, (1-\sigma_{jk})\underline{x}\}\bigr)\bigr]^{-1} > 0$. Note that \eqref{eq:app_viab_upper}--\eqref{eq:app_viab_lower} are conservative uniform-box sufficient conditions; in a sparse heterogeneous network where tariffs $\theta_{ik\ell}$ apply only to cross-bloc links, the actual sector-specific viability domain is strictly larger.

\subsection{Exact Linearity, Zero Mean Sinking, and Tariff Invariance under Cobb--Douglas}
\label{app:cd_exact}

When $\sigma_{jk} = \epsilon_i = \eta_i = 1$ for all $i, j, k$, the three tiers in \eqref{eq:tier1}--\eqref{eq:tier3} reduce to an exact affine system in log-prices $\mathbf{x} \in \mathbb{R}^{RN}$:
\begin{equation}
  x_{jk} = -\ln z_{jk} + \sum_{i=1}^{N} \gamma_{ijk} \omega_{ijk} x_{ik}
  + \sum_{i=1}^{N} \sum_{\ell \neq k} \gamma_{ijk} (1 - \omega_{ijk}) \mu_{ik\ell} x_{i\ell}
  + v_{jk}(\boldsymbol{\theta}),
  \label{eq:app_cd_linear}
\end{equation}
where $v_{jk}(\boldsymbol{\theta}) \equiv \sum_{i=1}^{N} \sum_{\ell \neq k} \gamma_{ijk} (1 - \omega_{ijk}) \mu_{ik\ell} \ln(1 + \theta_{ik\ell})$ depends solely on tariffs. Writing \eqref{eq:app_cd_linear} in matrix form as $\mathbf{x} = -\ln \mathbf{z} + \mathbf{A} \mathbf{x} + \mathbf{v}(\boldsymbol{\theta})$, every row sum of the nonnegative matrix $\mathbf{A}$ equals $1 - \alpha_{jk} < 1$, so $\|\mathbf{A}\|_\infty = \max_{j,k}(1 - \alpha_{jk}) < 1$ and the Leontief inverse $(I - \mathbf{A})^{-1} = \sum_{m=0}^{\infty} \mathbf{A}^m$ exists. Hence the unique equilibrium log-price vector separates additively into deterministic and stochastic components:
\begin{equation}
  \mathbf{x}^*(\ln \mathbf{z}; \boldsymbol{\theta})
  = (I - \mathbf{A})^{-1} \mathbf{v}(\boldsymbol{\theta}) - (I - \mathbf{A})^{-1} \ln \mathbf{z}
  = \mathbf{x}^*(\mathbf{0}; \boldsymbol{\theta}) - (I - \mathbf{A})^{-1} \ln \mathbf{z}.
  \label{eq:app_cd_sol}
\end{equation}
Similarly, the final-demand price index \eqref{eq:final_demand} is affine in $\mathbf{x}^*$, $\ln P_k(\mathbf{x}^*; \boldsymbol{\theta}) = \mathbf{m}_k^\top \mathbf{x}^* + d_k(\boldsymbol{\theta})$, where $\mathbf{m}_k \in \mathbb{R}_+^{RN}$ collects the direct final-demand weights $\lambda_{ik}\omega_{ik}^{\mathrm{FD}}$ and $\lambda_{ik}(1-\omega_{ik}^{\mathrm{FD}})\mu_{ik\ell}^{\mathrm{FD}}$. Substituting \eqref{eq:app_cd_sol} into $a_k(\ln \mathbf{z}; \boldsymbol{\theta}) = -\ln P_k$ yields
\begin{equation}
  \bar{a}_k^{\mathrm{CD}}(\boldsymbol{\theta}) = -\mathbf{m}_k^\top (I - \mathbf{A})^{-1} \mathbf{v}(\boldsymbol{\theta}) - d_k(\boldsymbol{\theta}),
  \qquad
  \tilde{a}_k^{\mathrm{CD}}(\ln \mathbf{z}; \boldsymbol{\theta}) = \mathbf{m}_k^\top (I - \mathbf{A})^{-1} \ln \mathbf{z}.
  \label{eq:app_cd_domar}
\end{equation}
Equation~\eqref{eq:app_cd_domar} establishes two exact benchmark properties: (i) because $\mathbb{E}[\ln \mathbf{z}] = \mathbf{0}$, linearity of expectation gives $\mathrm{MS}_k^{\mathrm{CD}} \equiv \mathbb{E}[\tilde{a}_k^{\mathrm{CD}}] = \mathbf{m}_k^\top (I - \mathbf{A})^{-1} \mathbb{E}[\ln \mathbf{z}] = 0$ identically to all orders; and (ii) because $\tilde{a}_k^{\mathrm{CD}}$ does not depend on $\boldsymbol{\theta}$ and is a linear combination of independent zero-mean Gaussian variables, the entire stochastic distribution ($\mathrm{SD}_k^{\mathrm{CD}}$, $\mathrm{Q01}_k^{\mathrm{CD}}$, and $\mathrm{Skew}_k^{\mathrm{CD}} \equiv 0$) is invariant to tariffs under Cobb--Douglas technologies.

\subsection{Second-Order Expansion of Log-CES Aggregators and Tariff Envelope Identity}
\label{app:second_order}

\paragraph{Derivation of \eqref{eq:jensen_ces}}
Differentiating the gradient \eqref{eq:app_grad} of $M_\varrho(\mathbf{y}; \mathbf{s})$ once more gives the Hessian
\begin{equation}
  \frac{\partial^2 M_\varrho(\mathbf{y}; \mathbf{s})}{\partial y_n \partial y_r}
  = (1 - \varrho) \bigl( \tilde{s}_n(\mathbf{y})\, \delta_{nr} - \tilde{s}_n(\mathbf{y})\, \tilde{s}_r(\mathbf{y}) \bigr),
  \label{eq:app_hessian}
\end{equation}
where $\delta_{nr}$ is the Kronecker delta. Expanding $M_\varrho(\mathbf{y}; \mathbf{s})$ to second order around any point $\bar{\mathbf{y}}$ with equilibrium shares $\bar{\mathbf{s}} = \tilde{\mathbf{s}}(\bar{\mathbf{y}})$ yields, for $\Delta \mathbf{y} \equiv \mathbf{y} - \bar{\mathbf{y}}$,
\begin{align*}
  M_\varrho(\mathbf{y}; \mathbf{s}) - M_\varrho(\bar{\mathbf{y}}; \mathbf{s})
  &= \sum_{n=1}^{m} \bar{s}_n \Delta y_n
     + \frac{1 - \varrho}{2} \left[ \sum_{n=1}^{m} \bar{s}_n (\Delta y_n)^2 - \left( \sum_{n=1}^{m} \bar{s}_n \Delta y_n \right)^2 \right]
     + O(\|\Delta \mathbf{y}\|^3) \\
  &= \sum_{n=1}^{m} \bar{s}_n \Delta y_n + \frac{1 - \varrho}{2}\, \Var_{\bar{s}}(\Delta \mathbf{y}) + O(\|\Delta \mathbf{y}\|^3).
\end{align*}
Taking expectations around $\bar{\mathbf{y}} = \mathbb{E}[\mathbf{y}]$ (or around the deterministic equilibrium $\mathbf{x}^*(\mathbf{0}; \boldsymbol{\theta})$) directly gives \eqref{eq:jensen_ces}. When $\varrho < 1$, the Hessian \eqref{eq:app_hessian} is positive semidefinite ($M_\varrho$ is globally convex in $\mathbf{y}$), so Jensen's inequality guarantees $\mathbb{E}[M_\varrho(\mathbf{y}; \mathbf{s})] \ge M_\varrho(\mathbb{E}[\mathbf{y}]; \mathbf{s})$ globally with strict inequality whenever relative input prices vary.

\paragraph{Derivation of \eqref{eq:det_envelope}}
Let a uniform ad valorem tariff $\theta \ge 0$ be applied to a set of bilateral links $\mathcal{L}$, and write $\varphi \equiv \ln(1 + \theta)$. At the deterministic equilibrium $\bar{\mathbf{x}}(\varphi) \equiv \mathbf{x}^*(\mathbf{0}; \boldsymbol{\theta})$, differentiating the fixed-point identity $\bar{\mathbf{x}}(\varphi) = T(\bar{\mathbf{x}}(\varphi); \mathbf{0}, \varphi)$ with respect to $\varphi$ yields
\begin{equation*}
  \frac{d \bar{\mathbf{x}}}{d\varphi} = \tilde{\mathbf{A}}(\varphi)\, \frac{d \bar{\mathbf{x}}}{d\varphi} + \tilde{\mathbf{v}}_{\mathcal{L}}(\varphi)
  \quad \Longrightarrow \quad
  \frac{d \bar{\mathbf{x}}}{d\varphi} = \bigl(I - \tilde{\mathbf{A}}(\varphi)\bigr)^{-1} \tilde{\mathbf{v}}_{\mathcal{L}}(\varphi),
\end{equation*}
where $\tilde{\mathbf{A}}(\varphi) = J_T(\bar{\mathbf{x}}(\varphi))$ is the matrix of endogenous equilibrium intermediate shares (with $\|\tilde{\mathbf{A}}(\varphi)\|_\infty \le 1 - \underline{\alpha} < 1$) and $[\tilde{\mathbf{v}}_{\mathcal{L}}(\varphi)]_{jk} = \sum_{(i,k,\ell) \in \mathcal{L}} \tilde{\gamma}_{ijk}(1 - \tilde{\omega}_{ijk})\tilde{\mu}_{ik\ell}$ is sector $(j,k)$'s direct equilibrium expenditure share on tariffed intermediate links. Differentiating $\bar{a}_k(\varphi) = -\ln P_k(\bar{\mathbf{x}}(\varphi); \varphi)$ then gives
\begin{equation}
  \frac{\partial \bar{a}_k(\varphi)}{\partial \varphi}
  = -\Bigl[ \tilde{d}_{k,\mathcal{L}}(\varphi) + \tilde{\mathbf{m}}_k(\varphi)^\top \bigl(I - \tilde{\mathbf{A}}(\varphi)\bigr)^{-1} \tilde{\mathbf{v}}_{\mathcal{L}}(\varphi) \Bigr]
  \equiv -\tilde{s}_k^{\mathcal{L}}(\theta),
  \label{eq:app_env_proof}
\end{equation}
where $\tilde{d}_{k,\mathcal{L}}(\varphi)$ is country $k$'s direct final-demand expenditure share on tariffed links and $\tilde{\mathbf{m}}_k(\varphi)$ is the vector of endogenous final-demand weights. Thus $\tilde{s}_k^{\mathcal{L}}(\theta)$ equals the exact total (direct plus network-indirect) equilibrium expenditure share falling on tariffed links at tariff rate $\theta$. Under gross complementarity ($\sigma_{jk}, \epsilon_i, \eta_i < 1$), higher $\theta$ raises the relative prices of tariff-exposed inputs, expanding $\tilde{\mu}_{ik\ell}$, $1-\tilde{\omega}_{ijk}$, and $\tilde{\gamma}_{ijk}$ along tariffed paths and thereby increasing $\tilde{s}_k^{\mathcal{L}}(\theta)$ with $\theta$.

\section*{Declarations}
\subsubsection*{Data Availability}
The replication package, including the Python codes and precomputed outputs used in this study, is available on Zenodo at \url{https://doi.org/10.5281/zenodo.XXXXXXX}.


\raggedright
\bibliography{BIBFILE}

@article{acemoglu2012network,
  author  = {Acemoglu, Daron and Carvalho, Vasco M. and Ozdaglar, Asuman and Tahbaz-Salehi, Alireza},
  title   = {The Network Origins of Aggregate Fluctuations},
  journal = {Econometrica},
  year    = {2012},
  volume  = {80},
  number  = {5},
  pages   = {1977--2016}
}

@article{armington1969theory,
  author  = {Armington, Paul S.},
  title   = {A Theory of Demand for Products Distinguished by Place of Production},
  journal = {IMF Staff Papers},
  year    = {1969},
  volume  = {16},
  number  = {1},
  pages   = {159--178}
}

@article{atalay2017important,
  author  = {Atalay, Enghin},
  title   = {How Important Are Sectoral Shocks?},
  journal = {American Economic Journal: Macroeconomics},
  year    = {2017},
  volume  = {9},
  number  = {4},
  pages   = {254--280},
  doi     = {10.1257/mac.20160353}
}

@article{baqaee2019macroeconomic,
  author  = {Baqaee, David Rezza and Farhi, Emmanuel},
  title   = {The Macroeconomic Impact of Microeconomic Shocks: Beyond {Hulten}'s Theorem},
  journal = {Econometrica},
  year    = {2019},
  volume  = {87},
  number  = {4},
  pages   = {1155--1203}
}

@article{berry1994estimating,
  author  = {Berry, Steven T.},
  title   = {Estimating Discrete-Choice Models of Product Differentiation},
  journal = {The RAND Journal of Economics},
  year    = {1994},
  volume  = {25},
  number  = {2},
  pages   = {242--262}
}

@article{boehm2019input,
  author  = {Boehm, Christoph E. and Flaaen, Aaron and Pandalai-Nayar, Nitya},
  title   = {Input Linkages and the Transmission of Shocks: Firm-Level Evidence from the 2011 {T\={o}hoku} Earthquake},
  journal = {The Review of Economics and Statistics},
  year    = {2019},
  volume  = {101},
  number  = {1},
  pages   = {60--75},
  doi     = {10.1162/rest_a_00750}
}

@article{bonadio2021global,
  author  = {Bonadio, Barth{\'e}l{\'e}my and Huo, Zhen and Levchenko, Andrei A. and Pandalai-Nayar, Nitya},
  title   = {Global Supply Chains in the Pandemic},
  journal = {Journal of International Economics},
  year    = {2021},
  volume  = {133},
  pages   = {103534},
  doi     = {10.1016/j.jinteco.2021.103534}
}

@article{carvalho2021supply,
  author  = {Carvalho, Vasco M. and Nirei, Makoto and Saito, Yukiko U. and Tahbaz-Salehi, Alireza},
  title   = {Supply Chain Disruptions: Evidence from the {Great East Japan Earthquake}},
  journal = {The Quarterly Journal of Economics},
  year    = {2021},
  volume  = {136},
  number  = {2},
  pages   = {1255--1321},
  doi     = {10.1093/qje/qjaa044}
}

@article{caselli2020diversification,
  author  = {Caselli, Francesco and Koren, Mikl{\'o}s and Lisicky, Milan and Tenreyro, Silvana},
  title   = {Diversification Through Trade},
  journal = {The Quarterly Journal of Economics},
  year    = {2020},
  volume  = {135},
  number  = {1},
  pages   = {449--502},
  doi     = {10.1093/qje/qjz028}
}

@techreport{eppinger2021decoupling,
  author      = {Eppinger, Peter and Felbermayr, Gabriel J. and Krebs, Oliver and Kukharskyy, Bohdan},
  title       = {Decoupling Global Value Chains},
  institution = {CESifo},
  type        = {CESifo Working Paper},
  number      = {9079},
  year        = {2021}
}

@article{feenstra2018search,
  author  = {Feenstra, Robert C. and Luck, Philip and Obstfeld, Maurice and Russ, Katheryn N.},
  title   = {In Search of the {Armington} Elasticity},
  journal = {The Review of Economics and Statistics},
  year    = {2018},
  volume  = {100},
  number  = {1},
  pages   = {135--150}
}

@article{grossman2023supply,
  author  = {Grossman, Gene M. and Helpman, Elhanan and Lhuillier, Hugo},
  title   = {Supply Chain Resilience: Should Policy Promote International Diversification or Reshoring?},
  journal = {Journal of Political Economy},
  year    = {2023},
  volume  = {131},
  number  = {12},
  pages   = {3462--3496},
  doi     = {10.1086/725173}
}

@article{sanderson2016weak,
  author  = {Sanderson, Eleanor and Windmeijer, Frank},
  title   = {A Weak Instrument {$F$}-Test in Linear {IV} Models with Multiple Endogenous Variables},
  journal = {Journal of Econometrics},
  year    = {2016},
  volume  = {190},
  number  = {2},
  pages   = {212--221},
  doi     = {10.1016/j.jeconom.2015.06.004}
}

@article{sato1976ideal,
  author  = {Sato, Kazuo},
  title   = {The Ideal Log-Change Index Number},
  journal = {The Review of Economics and Statistics},
  year    = {1976},
  volume  = {58},
  number  = {2},
  pages   = {223--228}
}

@article{timmer2015illustrated,
  author  = {Timmer, Marcel P. and Dietzenbacher, Erik and Los, Bart and Stehrer, Robert and de Vries, Gaaitzen J.},
  title   = {An Illustrated User Guide to the {World Input--Output Database}: The Case of Global Automotive Production},
  journal = {Review of International Economics},
  year    = {2015},
  volume  = {23},
  number  = {3},
  pages   = {575--605}
}

@techreport{timmer2016anatomy,
  author      = {Timmer, Marcel P. and Los, Bart and Stehrer, Robert and de Vries, Gaaitzen J.},
  title       = {An Anatomy of the Global Trade Slowdown Based on the {WIOD} 2016 Release},
  institution = {Groningen Growth and Development Centre, University of Groningen},
  type        = {GGDC Research Memorandum},
  number      = {GD-162},
  year        = {2016}
}

@article{vartia1976ideal,
  author  = {Vartia, Yrj{\"o} O.},
  title   = {Ideal Log-Change Index Numbers},
  journal = {Scandinavian Journal of Statistics},
  year    = {1976},
  volume  = {3},
  number  = {3},
  pages   = {121--126}
}

\end{document}